\documentclass{article}

\usepackage[T1]{fontenc}
\usepackage[tt=false,type1=true]{libertine}
\usepackage[varqu]{zi4}
\usepackage{amsmath,bm}
\usepackage[libertine]{newtxmath}

\usepackage[margin=1in,right=0.7in]{geometry}
\usepackage[parfill,skip=6pt]{parskip}

\usepackage{booktabs}
\usepackage{graphicx}
\usepackage{xcolor}
\usepackage{enumitem}
\usepackage{float}
\newfloat{algorithm}{H}{loa}
\floatname{algorithm}{Algorithm}

\usepackage{etoolbox}
\newtoggle{arxiv}
\toggletrue{arxiv}

\usepackage[style=authoryear-comp,sorting=nyt,maxcitenames=2,mincitenames=1,maxbibnames=10,
            minbibnames=1,giveninits=true,useprefix=true,uniquename=false,uniquelist=false,dashed=false,
            doi=true,url=false,isbn=false,eprint=true,texencoding=ascii,bibencoding=utf8]{biblatex}
\DefineBibliographyStrings{english}{andothers={et al}}
\DeclareDelimFormat{nameyeardelim}{\addspace}

\DeclareNameAlias{sortname}{family-given}
\DeclareNameAlias{default}{family-given}

\DeclareDelimFormat{finalnamedelim}{\addspace\bibstring{and}\space}
\DeclareFieldFormat*{title}{#1}
\DeclareFieldFormat{pages}{#1}
\DeclareFieldFormat[article]{volume}{\mkbibbold{#1}}
\AtEveryBibitem{\clearfield{month}\ifentrytype{article}{\clearfield{number}}{}}
\renewbibmacro{in:}{}

\usepackage[hidelinks]{hyperref}
\usepackage[noabbrev]{cleveref}
\crefname{algorithm}{algorithm}{algorithms}
\Crefname{algorithm}{Algorithm}{Algorithms}

\usepackage{pgfplots}
\pgfplotsset{compat=1.18}
\usepgfplotslibrary{groupplots}
\usetikzlibrary{arrows.meta,calc}
\definecolor{vizA}{HTML}{2A78D6}
\definecolor{vizB}{HTML}{EB6834}
\definecolor{vizC}{HTML}{1BAF7A}
\definecolor{vizgrid}{HTML}{D8D7D2}
\definecolor{vizaxis}{HTML}{6B6A66}
\definecolor{vizink}{HTML}{3D3C39}
\tikzset{vizlabel/.style={font=\scriptsize, text=vizink, inner sep=1.5pt}}

\newcommand{\jump}[1]{\llbracket #1 \rrbracket}

\iftoggle{arxiv}{\patchcmd{\quotation}{\listparindent 1.5em}{\listparindent 0pt}{}{}}{}

\usepackage{authblk}
\usepackage{orcidlink}

\title{Gradient recovery at tissue interfaces: a source of variation in
transcranial magnetic stimulation electric-field modeling}
\author[1]{Sriman Achanta\,\orcidlink{0009-0006-4686-2652}}
\author[2]{Sergey N Makaroff\,\orcidlink{0000-0003-0478-8248}}
\author[3,4]{Ravi L Hadimani\thanks{Corresponding author: rhadimani@vcu.edu}\,\orcidlink{0000-0001-5939-556X}}
\affil[1]{Department of Computer Science, Virginia Commonwealth University, United States of America}
\affil[2]{Department of Mathematical Sciences, Worcester Polytechnic Institute, United States of America}
\affil[3]{Department of Mechanical and Nuclear Engineering, Virginia Commonwealth University, United States of America}
\affil[4]{Department of Biomedical Engineering, Virginia Commonwealth University, United States of America}
\date{}

\begin{document}

\maketitle

\begin{abstract}
\iftoggle{arxiv}{%
Studies of transcranial magnetic stimulation (TMS) report the peak electric field, its location
and cortical surface maps from first-order finite-element models, whose field is constant within
each element. These point values come from a gradient-recovery rule that studies rarely state. At
a tissue interface the normal field jumps by the conductivity ratio, and a rule that
keeps one value per node cannot represent the jump. We measured how much the rule changes
reported quantities and introduce harmonic-constrained patch recovery, which fits the potential
separately within each tissue in a harmonic polynomial basis. We applied it and three common rules
to identical solved fields for 400 subject-target pairs from 100 public head models, and ranked
their accuracy on manufactured solutions at planar and spherical interfaces. The two SPR rules gave
a peak field a median of 1.8\% and 2.3\% below that of harmonic recovery, about half its
coefficient of variation under conductivity uncertainty (4.1\%), and the element field one 11\%
above it. The SPR rules moved the peak by a median of 0.5 and 1.4 mm, and by more than 10 mm in 39
and 52 of the 400 pairs. The region-of-interest mean changed by less than 1\%. At the interfaces with known solutions, harmonic recovery kept its interior convergence order, the
one-value-per-node rule did not converge, and harmonic recovery had 8.7 times lower error than
the same patch fit restricted to one tissue. Peak values, peak locations and surface maps depend
on the recovery rule, which should be reported with them. Harmonic recovery represents both sides
of an interface and adds about 4\% to the cost of one coil placement.
}{%
\textit{Objective.} Studies of transcranial magnetic stimulation (TMS) report the peak electric
field, its location and cortical surface maps from first-order finite-element models, whose field
is constant within each element. These point values come from a gradient-recovery rule that
studies rarely state. At a tissue interface the normal field jumps by the conductivity ratio, and
a rule that keeps one value per node cannot represent the jump. We measured how much
the rule changes reported quantities and introduce a rule that represents the jump.

\textit{Approach.} Harmonic-constrained patch recovery fits the electric potential separately
within each tissue with harmonic polynomials, which satisfy Laplace's equation as the potential
does there. We applied it and three common rules to identical solved fields for 400
subject-target pairs from 100 public head models: the element field and superconvergent patch
recovery (SPR) within each tissue or over the whole mesh. We ranked their accuracy on manufactured
solutions at planar and spherical interfaces.

\textit{Main results.} The two SPR rules gave a peak field a median of $1.8\%$ and $2.3\%$
below that of harmonic recovery, about half its coefficient of variation under conductivity
uncertainty ($4.1\%$), and the element field one $11\%$ above it. The SPR rules moved the peak by a
median of $0.5$ and $1.4\,\mathrm{mm}$, and by more than $10\,\mathrm{mm}$ in 39 and 52 of the 400
pairs. The region-of-interest mean changed by less than $1\%$. At interfaces with known
solutions, harmonic recovery kept its interior convergence order and had $8.7$ times lower error
than SPR within each tissue, and SPR over the whole mesh did not converge.

\textit{Significance.} Peak values, peak locations and surface maps depend on the recovery rule,
which should be reported with them. Harmonic recovery represents both sides of an interface and
adds about $4\%$ to the cost of one coil placement.
}
\end{abstract}

\nottoggle{arxiv}{%
  \begin{center}\begin{minipage}{0.86\textwidth}\small
  \textit{Keywords}: transcranial magnetic stimulation, electric field modeling, finite element
  method, gradient recovery, superconvergent patch recovery, harmonic-constrained patch recovery,
  tissue interfaces, reproducibility
  \end{minipage}\end{center}
}{}

\section{Introduction}
\label{sec:intro}

Transcranial magnetic stimulation (TMS) is used to treat depression and other neurological and
psychiatric disorders \parencite{lefaucheur2020guidelines} and to study cortical function. Its effect
depends on the electric field (E-field) induced in the cortex, which varies between individuals
with anatomy such as the brain-scalp distance \parencite{syeda2017anatomical}. The modeled field at
the target is associated with motor threshold and with the response to intermittent theta burst
stimulation \parencite{mittal2022neuroanatomy}. Subject-specific field models are therefore used to
select targets, compare coils and normalize dose across subjects and coils
\parencite{weise2020localize, numssen2021mapping, weise2023protocol, kim2026standardizing}. The values
these models report depend on how they are built, and the effects of segmentation
\parencite{puonti2020charm}, tissue conductivity \parencite{saturnino2019conductivity}, mesh resolution
\parencite{gomez2020accuracy} and the choice of outcome measure \parencite{vanhoornweder2023outcomes} have
each been studied.

Most models solve for the electric potential with first-order (P1) tetrahedral finite elements
\parencite{saturnino2019fem, saturnino2019simnibs}, which give a field that is constant within each
element. Many of the quantities that studies report need the field at points rather than element
averages: the peak field and its location, high percentiles, maps on the cortical surface, and the
field components normal and tangential to that surface. In a review of 202 modeling studies, \textcite{vanhoornweder2023outcomes} found that 45 reported
the 100th-percentile field, and that 47 of 111 surface-level outcome measures used the normal or
tangential component. These point values come from a gradient-recovery rule, a
post-processing step that turns the element field into a field at the mesh nodes by fitting the
element values in the patch of elements around each node. SimNIBS uses
superconvergent patch recovery \parencite[SPR;][]{zienkiewicz1992spr1, saturnino2019fem}, and recent
accelerated solvers apply the same step \parencite{cao2025fast}. Studies rarely state which rule
produced their values.

Point values at tissue boundaries are known to be fragile. \textcite{vanhoornweder2023outcomes} also found that
the 100th percentile exceeded the 99.999th by 20\% to 111\% depending on the montage, at a location up
to 46\,mm away, and attributed the difference to numerical error.
\textcite{soldati2020errors} traced erroneous field maxima in tetrahedral head models to elements at
tissue boundaries, and a review written for clinicians notes that pointwise
estimates such as the maximum at tissue boundaries could be inaccurate even when the solution is
globally accurate \parencite{dannhauer2024efield}. \textcite{gomez2020accuracy} showed that SPR reduces the error
of first-order models over a region in spherical and realistic head models, but gives no
improvement where a tissue compartment is one element thick, and \textcite{makaroff2023direct}
found differences between finite-element and boundary-element solutions close to conductivity
boundaries. These studies scored the error over a region or
across codes. The effect of the recovery rule at tissue interfaces on the quantities studies report
has not been measured.

\begin{figure}[H]
  \centering
  \begin{tikzpicture}[
    font=\footnotesize,
    lbl/.style={font=\scriptsize},
    panel/.style={font=\small\bfseries, anchor=north west},
    title/.style={align=center, font=\scriptsize, anchor=south},
  ]

    \begin{scope}[shift={(0,0)}]
      \fill[vizA!12] (-1.5,-1.5) rectangle (1.5,1.5);
      \draw[line width=0.6pt, vizA!60] (0,0) circle (1.15);
      \foreach \a in {20,70,125,175,230,285,330}{
        \fill[vizA!85] (\a:0.72) circle (1.1pt);
      }
      \fill[black] (0,0) circle (1.7pt);
      \node[lbl, anchor=north] at (0,-0.16) {node};

      \node[panel] at (-1.45,1.45) {(a)};
      \node[title] at (0,1.62) {patch is a full ball,\\one value per node is enough};
      \node[lbl, anchor=north] at (0,-1.62) {$\sigma$ constant};
    \end{scope}

    \begin{scope}[shift={(5.2,0)}]
      \fill[vizA!12] (-1.5,0) rectangle (1.5,1.5);
      \fill[vizB!14] (-1.5,-1.5) rectangle (1.5,0);

      \draw[line width=0.6pt, vizA!60] (0,0) circle (1.15);
      \foreach \a in {25,72,128,162}{ \fill[vizA!85] (\a:0.72) circle (1.1pt); }
      \foreach \a in {198,232,288,335}{ \fill[vizB!85] (\a:0.72) circle (1.1pt); }

      \draw[line width=1.1pt] (-1.5,0) -- (1.5,0);
      \fill[black] (0,0) circle (1.7pt);

      \node[lbl] at (-1.05,0.72) {$\sigma_1$};
      \node[lbl] at (-1.05,-0.72) {$\sigma_2$};
      \node[lbl, anchor=north east, xshift=-2pt, yshift=-2pt] at (1.5,0) {interface};

      \node[panel] at (-1.45,1.45) {(b)};
      \node[title] at (0,1.62) {same-tissue patch is a half-ball,\\the fit cannot see across};
      \node[lbl, anchor=north] at (0,-1.62) {$\sigma$ jumps};
    \end{scope}

    \begin{scope}[shift={(10.4,0)}]
      \fill[vizA!12] (-1.5,0) rectangle (1.5,1.5);
      \fill[vizB!14] (-1.5,-1.5) rectangle (1.5,0);

      \draw[vizC, line width=1.6pt] (-0.45,1.02) -- (-0.45,-1.30);
      \node[lbl, anchor=south, vizC!60!black] at (-0.45,1.04) {$\sigma E_n$};

      \draw[vizB, line width=1.6pt] (1.28,1.02) -- (1.28,0);
      \draw[vizB, line width=1.6pt] (0.20,0) -- (0.20,-1.30);
      \draw[vizB, dashed, line width=0.7pt] (1.28,0) -- (0.20,0);
      \node[lbl, anchor=south, vizB!70!black] at (0.74,1.04) {$E_n$};
      \draw[{Latex[length=3pt]}-{Latex[length=3pt]}, line width=0.5pt]
        (0.20,-0.55) -- node[lbl, below, inner sep=1.5pt] {$\times\,\sigma_1/\sigma_2$} (1.28,-0.55);

      \draw[line width=1.1pt] (-1.5,0) -- (1.5,0);
      \node[lbl] at (-1.22,0.72) {$\sigma_1$};
      \node[lbl] at (-1.22,-0.72) {$\sigma_2$};

      \node[panel] at (-1.45,1.45) {(c)};
      \node[title] at (0,1.62) {$\sigma E_n$ is continuous,\\so $E_n$ itself must jump};
      \node[lbl, anchor=north] at (0,-1.62) {value across the interface};
    \end{scope}

  \end{tikzpicture}

  \caption{Recovery-patch geometry. \textbf{(a)} An interior node has a full patch. \textbf{(b)} A
  same-tissue interface patch is a half-ball and cannot determine normal curvature without a
  constraint. \textbf{(c)} Current conservation makes $\sigma\bm{E}\cdot\bm{n}$ continuous but
  leaves $\bm{E}\cdot\bm{n}$ discontinuous across the interface.}
  \label{fig:patch}
\end{figure}
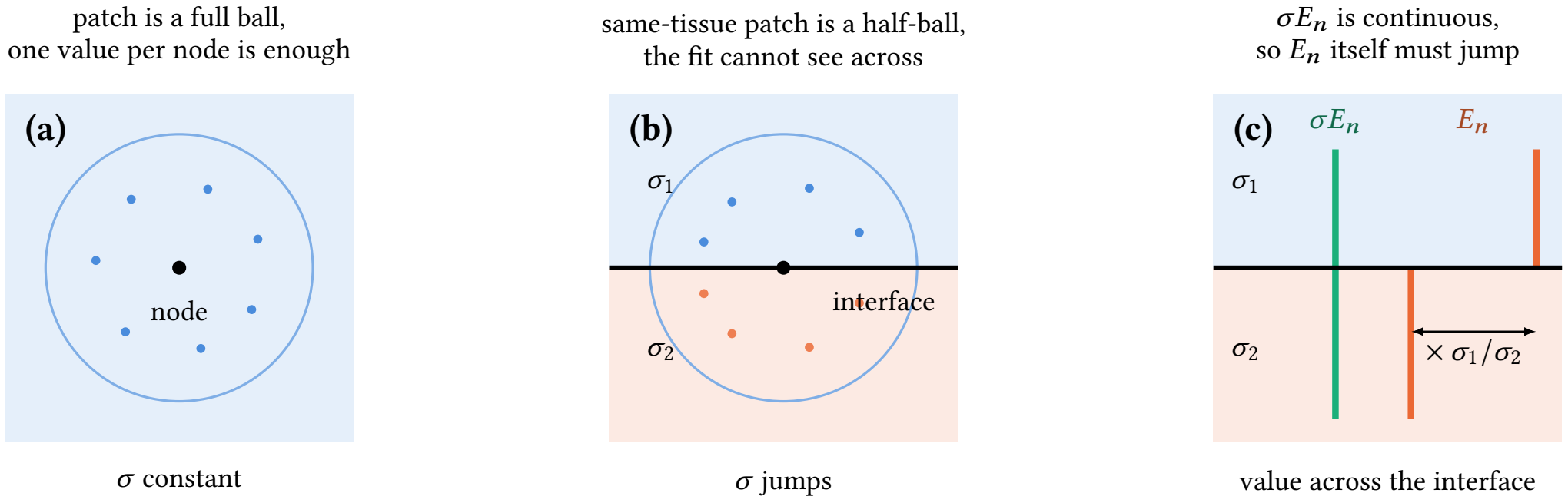

The recovery rule matters most at an interface. Where two tissues of different conductivity meet,
current conservation keeps the normal current continuous, so the normal component of the field
jumps by the conductivity ratio, about six between cerebrospinal fluid (CSF) and gray matter
(\cref{fig:patch}). A rule that keeps one value per node averages the two sides, at any mesh
resolution. In head models almost every gray-matter element has a node on an interface
(\cref{sec:results:location}), and the maximum field in a conductor
made of homogeneous tissues lies on an interface \parencite{heller1992brain}. The reported peak
therefore depends on how the rule treats the interface.

Here we measure how much the recovery rule changes the quantities TMS studies report, and introduce
harmonic-constrained patch recovery, a rule that represents both sides of an interface. It fits the
potential separately within each tissue with harmonic polynomials, because the potential satisfies
Laplace's equation inside a tissue of constant isotropic conductivity. At an interface a
same-tissue patch sees only one side (\cref{fig:patch}b), and the constraint keeps the fit stable
there. \textcite{guo2018recoveryI} fitted the potential separately in each subdomain at interface nodes of
two-dimensional meshes; the harmonic constraint and its verification in
three dimensions are new here. We verify the rule against problems with known solutions at planar
and spherical interfaces. We then apply it and three common rules to the same solved fields for 400
subject-target pairs from 100 public head models (\cref{fig:overview}), and compare the effect with
that of conductivity uncertainty and mesh resolution.

\section{Methods}
\label{sec:methods}

\input{figures/overview_colormaps}
\pgfplotstableread{figures/overview_head.dat}\ovhead
\pgfplotstableread{figures/overview_maps.dat}\ovmaps
\newcommand\ovget[3]{\pgfplotstablegetelem{0}{#2}\of#1\expandafter\let\csname#3\endcsname
  \pgfplotsretval}
\ovget\ovhead{xmin}{ovxmin}\ovget\ovhead{xmax}{ovxmax}
\ovget\ovhead{ymin}{ovymin}\ovget\ovhead{ymax}{ovymax}\ovget\ovhead{field_max}{ovfmax}
\ovget\ovhead{top_x}{ovtopx}\ovget\ovhead{top_y}{ovtopy}
\ovget\ovhead{bottom_x}{ovbotx}\ovget\ovhead{bottom_y}{ovboty}
\ovget\ovmaps{zoom_x}{ovzx}\ovget\ovmaps{zoom_y}{ovzy}\ovget\ovmaps{zoom_half}{ovzh}
\ovget\ovmaps{diff_lim}{ovdlim}
\pgfmathsetmacro\ovzxmin{\ovzx-\ovzh}\pgfmathsetmacro\ovzxmax{\ovzx+\ovzh}
\pgfmathsetmacro\ovzymin{\ovzy-\ovzh}\pgfmathsetmacro\ovzymax{\ovzy+\ovzh}
\pgfmathsetmacro\ovdmin{-\ovdlim}
\pgfplotstableread{figures/overview_peaks.dat}\ovpeaks
\newcommand\ovpeak[2]{%
  \pgfplotstablegetelem{#1}{x}\of\ovpeaks\expandafter\edef\csname ovp#2x\endcsname{\pgfplotsretval}%
  \pgfplotstablegetelem{#1}{y}\of\ovpeaks\expandafter\edef\csname ovp#2y\endcsname{\pgfplotsretval}}
\ovpeak{0}{raw}\ovpeak{1}{spr_global}\ovpeak{2}{spr_tissue}\ovpeak{3}{harmonic}
\newcommand\ovzoom[2]{%
  \addplot graphics[xmin=\ovzxmin, xmax=\ovzxmax, ymin=\ovzymin, ymax=\ovzymax]
    {figures/fig_overview_#1.png};
  \edef\ovown{(axis cs:\csname ovp#1x\endcsname,\csname ovp#1y\endcsname)}%
  \edef\ovharm{(axis cs:\ovpharmonicx,\ovpharmonicy)}%
  \draw[white, line width=1.7pt] \ovharm circle[radius=4pt];
  \draw[vizink, line width=0.7pt] \ovharm circle[radius=4pt];
  \fill[white] \ovown circle[radius=2.1pt];
  \fill[vizink] \ovown circle[radius=1.4pt];
  \node[vizlabel, anchor=south, font=\footnotesize, inner sep=2.5pt] at (rel axis cs:0.5,1) {#2};
}
\colorlet{ovcopper}{vizB!90!black}
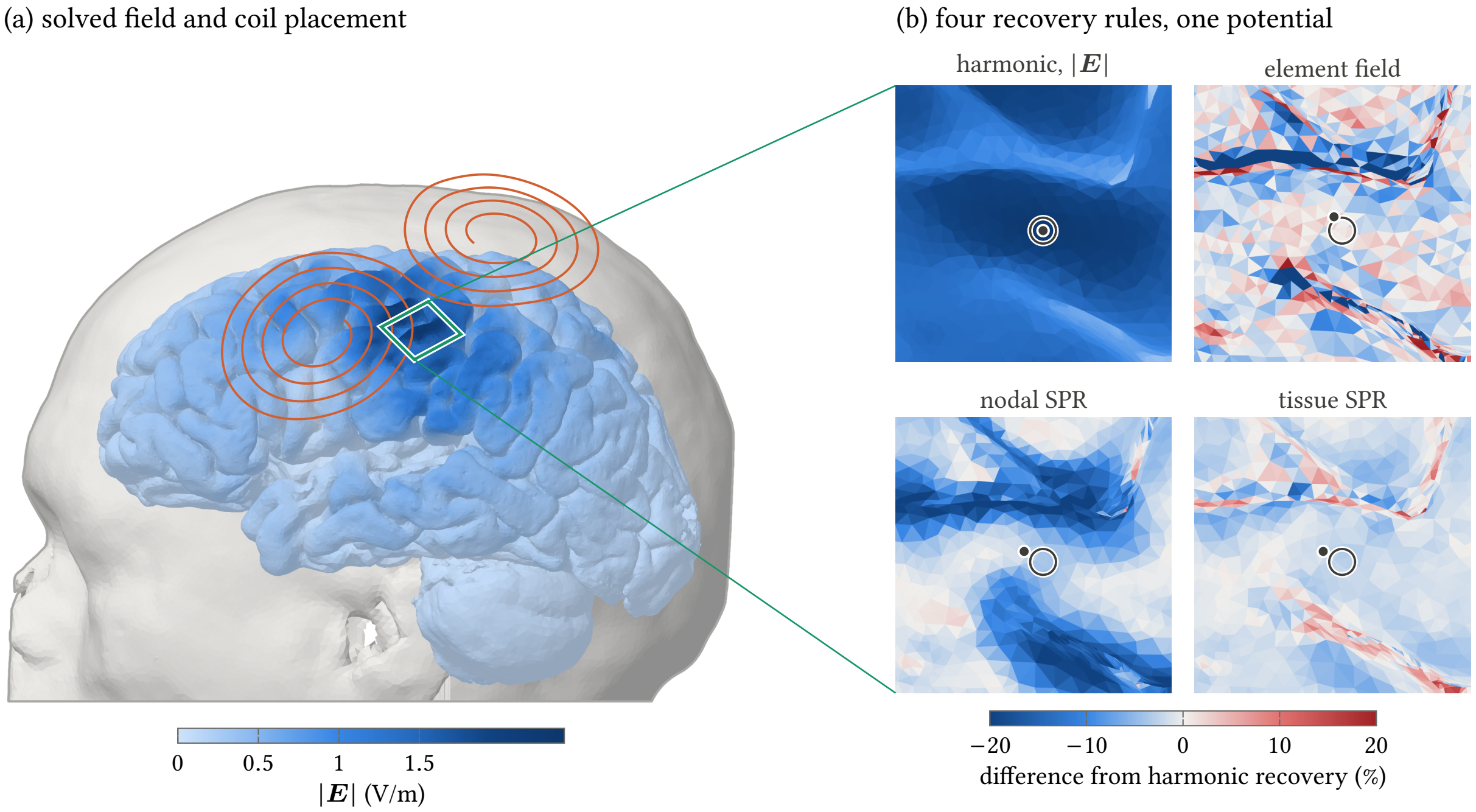
\begin{figure}[H]
  \centering
  \begin{tikzpicture}[
    panel/.style={font=\small, text=black, anchor=south west, inner sep=0pt},
    leader/.style={vizC!85!black, line width=0.5pt},
  ]
    \pgfplotsset{
      ovmap/.style={scale only axis, hide axis, enlargelimits=false, axis equal image,
                    clip=false},
      ovbar/.style={
        colorbar horizontal,
        colorbar style={
          hide x axis=false, hide y axis=false, axis lines=box, axis equal image=false,
          height=0.16cm, anchor=north,
          axis line style={vizaxis, line width=0.4pt},
          tick style={vizaxis, line width=0.4pt}, major tick length=2pt,
          tick label style={font=\footnotesize, /pgf/number format/fixed},
          xlabel style={font=\footnotesize, yshift=3pt},
        },
      },
    }

    \begin{axis}[ovmap, ovbar, name=head, width=8.0cm, height=8cm,
                 at={(0,0)}, anchor=south west,
                 xmin=\ovxmin, xmax=\ovxmax, ymin=\ovymin, ymax=\ovymax,
                 colormap name=mapsfield, point meta min=0, point meta max=\ovfmax,
                 colorbar style={width=4.2cm, at={(0.5,-0.04)}, xtick={0,0.5,1,1.5},
                                 xlabel={$\lvert\bm{E}\rvert$ (V/m)}}]
      \addplot graphics[xmin=\ovxmin, xmax=\ovxmax, ymin=\ovymin, ymax=\ovymax]
        {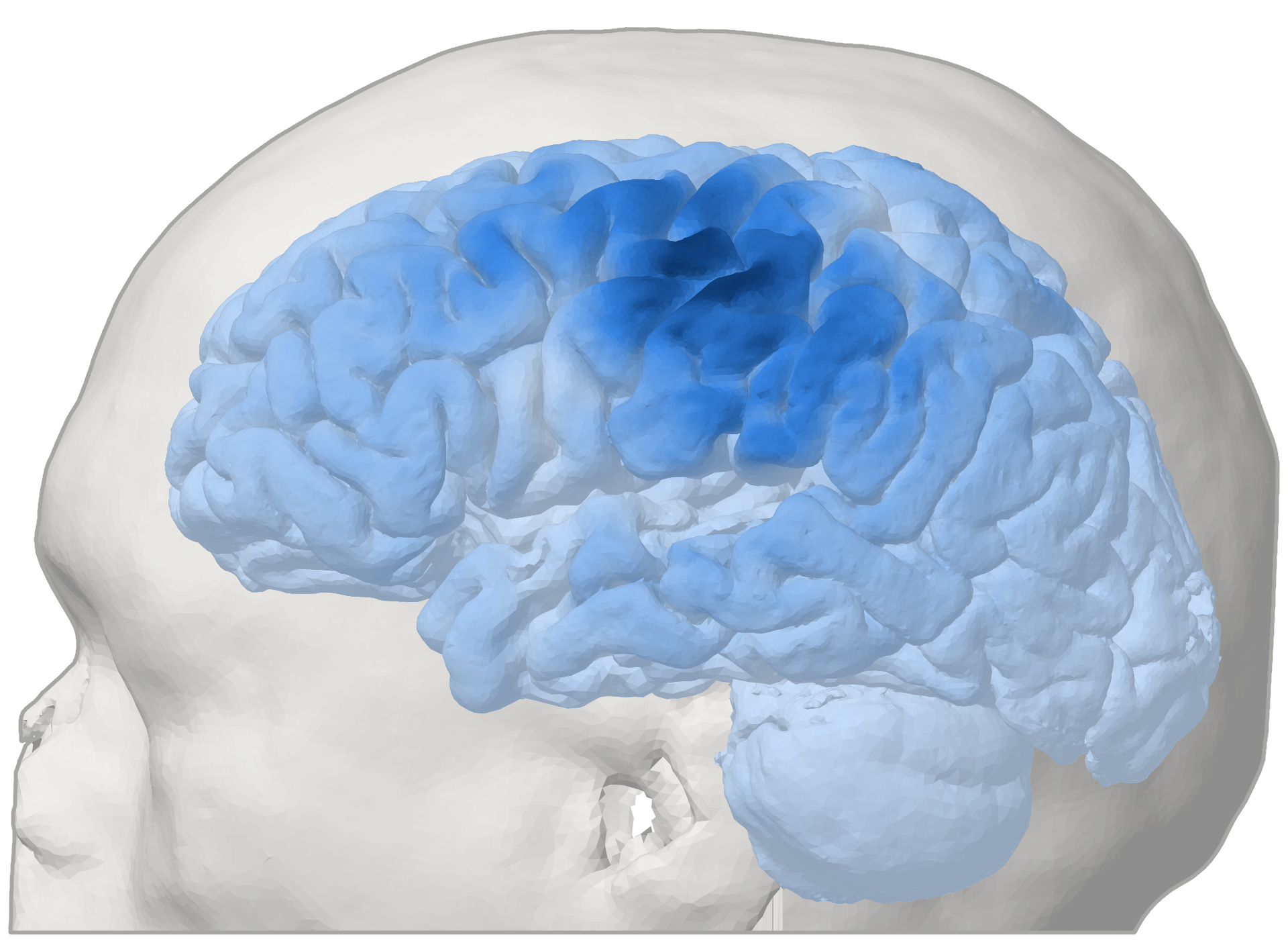};
      \addplot[ovcopper, line width=0.7pt, line join=round] table[x=x, y=y]
        {figures/overview_coil.dat};
      \addplot[white, line width=2.0pt] table[x=x, y=y] {figures/overview_window.dat}
        -- cycle;
      \addplot[vizC!85!black, line width=0.9pt] table[x=x, y=y] {figures/overview_window.dat}
        -- cycle;
      \coordinate (win top) at (axis cs:\ovtopx,\ovtopy);
      \coordinate (win bottom) at (axis cs:\ovbotx,\ovboty);
    \end{axis}

    \begin{axis}[ovmap, name=zglobal, width=3.0cm, height=3.0cm,
                 at={($(head.south east)+(1.7cm,0.15cm)$)}, anchor=south west,
                 xmin=\ovzxmin, xmax=\ovzxmax, ymin=\ovzymin, ymax=\ovzymax]
      \ovzoom{spr_global}{nodal SPR}
    \end{axis}
    \begin{axis}[ovmap, ovbar, name=ztissue, width=3.0cm, height=3.0cm,
                 at={($(zglobal.east)+(0.25cm,0)$)}, anchor=west,
                 xmin=\ovzxmin, xmax=\ovzxmax, ymin=\ovzymin, ymax=\ovzymax,
                 colormap name=mapsdiff, point meta min=\ovdmin, point meta max=\ovdlim,
                 colorbar style={width=4.2cm, at={(-0.042,-0.065)}, xtick={-20,-10,0,10,20},
                                 xlabel={difference from harmonic recovery (\%)}}]
      \ovzoom{spr_tissue}{tissue SPR}
    \end{axis}
    \begin{axis}[ovmap, name=zharm, width=3.0cm, height=3.0cm,
                 at={($(zglobal.north)+(0,0.6cm)$)}, anchor=south,
                 xmin=\ovzxmin, xmax=\ovzxmax, ymin=\ovzymin, ymax=\ovzymax]
      \ovzoom{harmonic}{harmonic, $\lvert\bm{E}\rvert$}
    \end{axis}
    \begin{axis}[ovmap, name=zraw, width=3.0cm, height=3.0cm,
                 at={($(zharm.east)+(0.25cm,0)$)}, anchor=west,
                 xmin=\ovzxmin, xmax=\ovzxmax, ymin=\ovzymin, ymax=\ovzymax]
      \ovzoom{raw}{element field}
    \end{axis}

    \draw[leader] (win top) -- (zharm.north west);
    \draw[leader] (win bottom) -- (zglobal.south west);

    \path let \p1 = (head.north west), \p2 = (zharm.north) in
      coordinate (titles) at (\x1, {max(\y1 + 0.3cm, \y2 + 0.55cm)});
    \node[panel] at (titles) {(a) solved field and coil placement};
    \node[panel] at (zharm.west |- titles) {(b) four recovery rules, one potential};
  \end{tikzpicture}
  \caption{Recovery rules applied to one solved field. \textbf{(a)} Cortex colored by the
  field strength $\lvert\bm{E}\rvert$ under harmonic recovery, with the two wings of the C-B70 coil
  at C3. \textbf{(b)} The square in (a), viewed along the coil axis: harmonic recovery on the color
  scale of (a), and the difference from it under each other rule. Open and filled circles mark the
  peak of harmonic recovery and each rule's own peak.}
  \label{fig:overview}
\end{figure}

\subsection{Forward model}
\label{sec:methods:fem}

The induced field is the sum of a coil term and a term from charge at conductivity changes,
\begin{equation}
  \bm{E} = -\nabla v - \frac{\partial \bm{A}}{\partial t},
  \label{eq:efield}
\end{equation}
where $\bm{A}$ is the magnetic vector potential of the coil and $v$ the electric potential.
Current conservation with no current leaving the head gives
\begin{equation}
  \nabla \cdot \left( \sigma \nabla v \right)
  = - \nabla \cdot \left( \sigma \frac{\partial \bm{A}}{\partial t} \right)
  \quad \text{in } \Omega,
  \qquad
  \sigma \left( \nabla v + \frac{\partial \bm{A}}{\partial t} \right) \cdot \bm{n} = 0
  \quad \text{on } \partial\Omega ,
  \label{eq:pde}
\end{equation}
on a conforming tetrahedral mesh $\Omega$ with nine tissue labels, each with an isotropic
conductivity $\sigma$ (\cref{sec:methods:cohort}). Coils are represented as magnetic dipoles outside
the head \parencite{drakaki2022coils}, so $\partial \bm{A}/\partial t$ is known in closed form throughout
$\Omega$.

We discretized $v$ with continuous piecewise-linear (P1) basis functions, as in SimNIBS
\parencite{saturnino2019fem} and solved the resulting system, which determines $v$ up to a constant,
with the cuNIBS solver \parencite{achanta2026cunibs}, conjugate gradients preconditioned by algebraic multigrid
\parencite{vanek1996amg}, to a relative residual of $10^{-5}$. A solve to $10^{-12}$ changed the field by
$3.2\times10^{-6}$. \textcite{achanta2026cunibs} describe the assembly, preconditioner
and arithmetic precision. The element field $\bm{E}_e$ follows from \cref{eq:efield} with the
gradient of $v$ on element $e$, which is constant there, and the mean of $\partial \bm{A}/\partial t$ over its four
nodes. Every recovery rule below was applied to the same solved potential of each coil placement.

\subsection{Gradient recovery}
\label{sec:methods:recovery}

Superconvergent patch recovery \parencite[SPR;][]{zienkiewicz1992spr1, zienkiewicz1992spr2} estimates the
field at a node from the element fields around it. At node $a$ it fits a linear polynomial
$p(\bm{x}) = [1, x, y, z]$ to the element fields at the barycenters $\bm{b}_e$ of the incident
tetrahedra by least squares and evaluates the fit at the node,
\begin{equation}
  \bm{E}^*_a = p(\bm{x}_a)^{\!\top} \bm{M}_a^{-1} \sum_{e \ni a} p(\bm{b}_e)\, \bm{E}_e,
  \qquad
  \bm{M}_a = \sum_{e \ni a} p(\bm{b}_e)\, p(\bm{b}_e)^{\!\top} .
  \label{eq:spr}
\end{equation}
The fit is linear in the element fields, so it is stored as one weight per node-element incidence
and reused for every placement.

Across an interface $\Gamma$ between two tissues, with unit normal $\bm{n}$ and $\jump{\cdot}$ the
difference between the two sides, the exact solution satisfies
\begin{equation}
  \jump{\sigma \bm{E} \cdot \bm{n}} = 0,
  \qquad
  \jump{\bm{n} \times \bm{E}} = \bm{0}
  \quad \text{on } \Gamma .
  \label{eq:jump}
\end{equation}
The normal component of $\bm{E}$ therefore jumps by the conductivity ratio, and the field at an
interface node has one value for each incident tissue (\cref{fig:patch}).

We compared four rules:
\begin{enumerate}[label=(\roman*),itemsep=1pt,topsep=2pt]
  \item the \emph{element field}, the field of each tetrahedron without recovery;
  \item \emph{nodal SPR}, \cref{eq:spr} over all incident tetrahedra regardless of tissue, which
        gives one value per node;
  \item \emph{tissue SPR}, \cref{eq:spr} over the incident tetrahedra of one tissue, which gives one
        value for each combination of a node and a tissue, which we call a slot;
  \item \emph{harmonic recovery}, described in \cref{sec:methods:harmonic}, which also gives one
        value per slot.
\end{enumerate}
A node on an interface lies on the boundary of its one-tissue patch. There a linear fit of the field
is poorly determined, and tissue SPR assigns the node the volume-weighted mean of its patch, a
one-sided average. Tissue SPR took this average at $81\%$ of the slots of the head models. Both SPR
rules take
the same average at outer-surface nodes, where a patch has fewer than four tetrahedra, and where the
weights of \cref{eq:spr} sum in magnitude to more than 8, which rejects only near-degenerate
patches.

SimNIBS writes the element field to its volume mesh. Its function \texttt{elm\_data2node\_data} applied to the whole mesh gives the same values as
nodal SPR (\cref{sec:results:verification}). SimNIBS applies it to the whole mesh when a field is
interpolated with \texttt{continuous=True}. Its interpolation to the middle gray-matter surface and
to volume grids defaults to \texttt{continuous=False}, which applies the same function to the mesh
cropped to each tissue and corresponds to tissue SPR.

\subsection{Harmonic-constrained recovery}
\label{sec:methods:harmonic}

Harmonic recovery fits the potential $v$ rather than the field. The coil term
$\partial \bm{A}/\partial t$ is known in closed form inside the head and is added exactly at the
node, so only $\nabla v$ is approximated. Inside a region of constant $\sigma$, \cref{eq:pde}
reduces to $\nabla^2 v = -\nabla \cdot (\partial \bm{A}/\partial t)$, and the vector potential of a
dipole outside the head is divergence-free inside it, so
\begin{equation}
  \nabla^2 v = 0 \qquad \text{within any region of constant } \sigma .
  \label{eq:harmonic}
\end{equation}
We fitted $v$ with harmonic polynomials, which satisfy \cref{eq:harmonic} exactly. The harmonic
basis of degree at most 2 has 9 functions rather than 10, and that of degree at most 3 has 16
rather than 20. The fit was differentiated analytically and combined with the coil field at the
node through \cref{eq:efield}. One fit is formed for each slot, so the recovered field has separate values on the two sides of an interface. At an interface the
same-tissue patch is approximately a half-ball, and an unconstrained fit cannot determine how the
potential curves normal to its flat side. The harmonic constraint ties that curvature to the
curvature along the interface, which the patch does sample.

A fit is rejected when its weights fail to differentiate its own basis functions exactly, to
rounding, or when its amplification bound exceeds 50, and the next lower basis is tried (\cref{alg:harmonic}). The amplification bound is the largest
absolute row sum of the fit's gradient weights times the patch half-width $h$. It differs from the SPR bound of 8 because it
measures a gradient rather than a weighted average: it states how far the recovered gradient can
exceed the range of the fitted potential, relative to the patch scale. The separate contributions of
fitting the potential, the cubic degree and the harmonic constraint were measured by refitting the
same patches with full and harmonic bases (\cref{app:ablation}).

\begin{algorithm}
  \centering
  \setlength{\fboxsep}{10pt}
  \fbox{%
    \begin{minipage}{0.92\textwidth}
      \small
      \textbf{Build, once per mesh.}
      \begin{enumerate}[label=\arabic*.,itemsep=1pt,topsep=2pt,parsep=0pt,leftmargin=*]
        \item Form one \emph{slot} per (node, tissue) incidence, so that a node has one fit per
              incident tissue.
        \item Take the slot's patch as the nodes of its same-tissue tetrahedra, extended by those
              nodes' first rings where the patch has fewer than $16$ nodes.
        \item Work in the node-centered frame scaled by $h$, the patch half-width in the infinity
              norm, so that offsets lie in $[-1,1]$.
        \item Fit $v$ in the largest basis the patch supports: $16$ harmonic cubics if it has at
              least $20$ nodes, else $9$ harmonic quadratics if it has at least $9$, else $4$
              linear polynomials. The cubic requires more nodes than terms, and the ring extension
              of step 2 gives the quadratic the same margin, because a square system interpolates
              and can return weights of order $10^{10}$ while reproducing the basis.
        \item Solve the normal equations for the weights $w_{mc}$ of patch node $m$ in component $c$
              of the gradient, in single precision with one step of iterative refinement. Accept
              the basis if the weights return the gradient of every basis function to a relative
              $10^{-5}$ and $h \, \max_{c} \sum_{m} \lvert w_{mc} \rvert \le 50$; otherwise try the next basis. A slot with no accepted basis has zero weights, which
              gives $\bm{E} = -\partial \bm{A}/\partial t$.
        \item Store the gradient weights $w_{mc}$, rows $1$ to $3$ of the inverted normal matrix
              applied to the basis at each patch node and divided by $h$, which evaluate the
              gradient at the patch center: one value per (slot, patch node, component).
      \end{enumerate}
      \smallskip
      \textbf{Apply, once per placement.}
      \begin{enumerate}[label=\arabic*.,itemsep=1pt,topsep=2pt,parsep=0pt,leftmargin=*,start=7]
        \item Accumulate $\nabla v_s = \sum_{m} \bm{W}_{sm} \, (v_m - v_{n_s})$, where $n_s$ is the
              slot's own node. The weights reproduce constants, so subtracting $v_{n_s}$ changes
              nothing in exact arithmetic and removes the common level of the potential
              before single-precision weights are applied.
        \item Set $\bm{E}_s = -\nabla v_s - (\partial \bm{A}/\partial t)(\bm{x}_{n_s})$, with the
              source term evaluated at the node.
      \end{enumerate}
    \end{minipage}%
  }
  \caption{Harmonic-constrained patch recovery. Steps 1--6 build the mesh-dependent weights once per
  subject; steps 7--8 apply them for each placement.}
  \label{alg:harmonic}
\end{algorithm}

\subsection{Reported quantities}
\label{sec:methods:quantities}

An interface node is a node shared by tetrahedra of more than one tissue, and an interface
tetrahedron is a tetrahedron with at least one interface node. All quantities were computed in gray
matter, with element averages weighted by tetrahedron volume. A recovered field was mapped back to
each tetrahedron as the mean of its four nodal values, which is the recovered field at the
barycenter, so that every rule is evaluated on the same elements as the element field. At
interface nodes, a gray-matter tetrahedron uses the gray-matter value of the recovered field.

The peak field is the largest field strength over gray-matter tetrahedra, and its location is the
barycenter of that tetrahedron. Because the fields share one mesh, a shift of the peak is either
zero or the distance between two element barycenters; the median gray-matter edge length was
$1.4\,\mathrm{mm}$ in the subject of \cref{fig:overview}. We therefore also report the center of gravity, the
centroid of the gray matter above half the $99.9$th-percentile field, weighted by volume and field
strength. Focality is the volume above the same threshold. The region of interest (ROI) is the gray
matter within $10\,\mathrm{mm}$ of a point $20\,\mathrm{mm}$ below the scalp at the target
electrode, along the inward normal.

\subsection{Verification at interfaces with known solutions}
\label{sec:methods:verification}

To rank the rules by accuracy, we used problems whose exact field is known on both sides of an
interface. Manufactured solutions at a planar and at a spherical conductivity interface give the
exact field on each side of the jump. They were solved on six planar and five spherical meshes of
increasing resolution, with interior nodes perturbed by $0$, $0.1$ or $0.25$ of the local spacing
to mimic the irregular elements of a head mesh (\cref{app:convergence}). The interface error is
the relative root-mean-square error over the slots at interface nodes, each against the exact field
on its own side. Observed orders are log-log slopes of the error against element size, with their
standard errors. The layered spherical conductor \parencite{heller1992brain} has a closed-form field over
a whole shell and measures each rule's error there, without isolating the interface.

\subsection{Head models and placements}
\label{sec:methods:heads}

The head-model analyses use 400 subject-target pairs: 100 head models, each at four 10-10 targets
(C3, F3, P3 and T7) read from the EEG cap stored with the model. The models were segmented with CHARM 4.6
\parencite{puonti2020charm} from the Human Connectome Project Young Adult scans \parencite{vanessen2013hcp}
distributed by \textcite{berger2025dataset}, are openly available \parencite{achanta2026heads},
and have $3.94$M to $5.53$M elements (median $4.79$M). Conductivities were the SimNIBS 4.6 defaults.
Placements used the MagVenture C-B70 coil \parencite{drakaki2022coils} with
$\mathrm{d}I/\mathrm{d}t = 1\times10^{6}\,\mathrm{A/s}$, at its resting placement
\parencite{achanta2026cunibs}: the casing rests on the scalp with a clearance of $4\,\mathrm{mm}$, and the
handle points $45^\circ$ from posterior toward the stimulated hemisphere.

\subsection{Interface-condition residual}
\label{sec:methods:residual}

Head models have no exact solution, so to test which rule is consistent with the physics at their
interfaces we measured how far each recovered field violates \cref{eq:jump}, which none of the
four rules imposes. At each node on a face between tissues $A$ and $B$, we formed an area-weighted
normal $\bm{n}$ and evaluated the recovered fields $\bm{E}_A$ and $\bm{E}_B$. With
$P = I - \bm{n}\bm{n}^{\mathsf{T}}$, each interface sample $i$, a node with a pair of tissues $(A, B)$, has
\begin{equation}
  \begin{aligned}
    r^{\mathrm{n}}_i &= (\sigma_A \bm{E}_A - \sigma_B \bm{E}_B) \cdot \bm{n},
    &\qquad
    s^{\mathrm{n}}_i &= \tfrac{1}{2}\left(\sigma_A \bm{E}_A + \sigma_B \bm{E}_B\right) \cdot \bm{n},
    \\
    r^{\mathrm{t}}_i &= \lVert P(\bm{E}_A - \bm{E}_B) \rVert,
    &\qquad
    s^{\mathrm{t}}_i &= \lVert P \tfrac{1}{2}(\bm{E}_A + \bm{E}_B) \rVert .
  \end{aligned}
  \label{eq:jumpres}
\end{equation}
The first residual measures the jump in normal current and the second the jump in tangential field.
Each residual is normalized by the population scale of the quantity it tests,
$\lvert r_i \rvert / \sqrt{\langle s^2 \rangle}$, with the mean taken over the interface samples of one
placement; normalizing by $s_i$ fails where the field is tangential. A subgroup is normalized by its
own scale. A placement, and then the cohort, is summarized by the median. Outer-surface nodes are
excluded. The element field has no nodal value and is scored on the two tetrahedra sharing each
face, and nodal SPR has one value per node, so its tangential residual is zero by construction.

For each interface sample we also recorded the number of incident tissues and the coherence deficit of
the incident faces, $1 - \lVert \sum_f A_f \bm{n}_f \rVert / \sum_f A_f$, which is zero on a locally
flat interface and grows as the faces turn away from one plane. Before applying the residual to head
models, we compared it with the true error on the manufactured problems.

\subsection{Effect on reported quantities in head models}
\label{sec:methods:cohort}

To measure how much the rule changes what a study would report, we applied the four rules to the
same solved fields of the 400 pairs. To test whether the effect depends on the coil, we repeated the 400 pairs
with each of the 25 database coils, each at its own resting placement, holding each mesh, operator
and recovery weights fixed. Confidence intervals were obtained by bootstrap resampling over
subjects, because the four targets of one subject share a mesh.

We set the effect of the rule against three other sources of variation in the same head models
\parencite{achanta2026cunibs}. The first is the difference between the element fields of cuNIBS
and SimNIBS for the 400 pairs. The second is the change from the finest mesh ($21.2$M elements)
to the standard mesh ($4.83$M) of one subject remeshed at several resolutions, at the four targets.
The third is the spread over 500 conductivity draws for each of the 400 pairs. Each tissue
conductivity was drawn independently from the distribution that \textcite{saturnino2019conductivity} derived from
measurements of fresh or living tissue, which we call the prior.
The spread of a quantity is its coefficient of variation over the draws, the standard deviation
divided by the mean.

To test whether the rule changes the field on the middle gray-matter surface, onto which SimNIBS
maps fields by default, we interpolated each field onto the middle surface that CHARM builds for
each head. As in SimNIBS, each vertex took the barycentric interpolation of the rule's gray-matter
nodal values over the gray-matter tetrahedron containing it, and the element field took that
tetrahedron's value. Vertices outside the gray matter, a median $2.4\%$, were left out. The normal
component used the area-weighted normal of the surface and was compared within $25\,\mathrm{mm}$
of the peak of harmonic recovery across the coil axis.

The cost of harmonic recovery was the difference between the medians of 30 placements with and
without it, on an NVIDIA RTX 5070 Ti and on an NVIDIA H100, and its operator build was timed once
per subject.

\section{Results}
\label{sec:results}

\subsection{Verification at interfaces with known solutions}
\label{sec:results:verification}

On regular meshes, harmonic recovery converged at second order at the interface as in the
interior, at both the planar and the spherical interface (\cref{tab:convergence}). Tissue SPR fell
from second order in the interior to first order at the interface, and nodal SPR did not converge:
under refinement its interface error stayed near $0.29$ at the planar interface and leveled off at
$0.32$ at the spherical one. The nodal recovery of SimNIBS gave the same interface errors as nodal
SPR, to within a relative $2\times10^{-8}$.

\begin{figure}[H]
  \centering
  \begin{tikzpicture}
    \begin{groupplot}[
      group style={group size=2 by 1, horizontal sep=1.6cm},
      width=0.46\textwidth, height=5.4cm,
      xmode=log, ymode=log, x dir=reverse,
      xlabel={mesh spacing $h$ (mm)},
      xtick={1.8,2.5,3.5,5,7,10}, xticklabels={1.8,2.5,3.5,5,7,10}, minor xtick={},
      grid=major, grid style={vizgrid, line width=0.3pt},
      tick align=outside, tick pos=left,
      label style={font=\small}, tick label style={font=\footnotesize},
      title style={font=\small},
      every axis plot/.append style={line width=1pt, mark size=2pt},
    ]
      \nextgroupplot[title={planar interface}, ylabel={relative error at the interface},
                     legend to name=convlegend, legend columns=3,
                     legend style={font=\footnotesize, draw=none, fill=none,
                                   cells={anchor=west}, column sep=8pt}]
        \addplot[vizB, mark=*]        table[x=h, y=spr_global] {figures/convergence_planar.dat};
        \addlegendentry{nodal SPR}
        \addplot[vizA, mark=square*]  table[x=h, y=spr_tissue] {figures/convergence_planar.dat};
        \addlegendentry{tissue SPR}
        \addplot[vizC, mark=triangle*, mark size=2.6pt]
                                      table[x=h, y=harmonic]   {figures/convergence_planar.dat};
        \addlegendentry{harmonic recovery}

      \nextgroupplot[title={spherical interface},
                     xtick={0.625,1.25,2.5,5,10},
                     xticklabels={0.625,1.25,2.5,5,10}, minor xtick={}]
        \addplot[vizB, mark=*]        table[x=h, y=spr_global] {figures/convergence_sphere.dat};
        \addplot[vizA, mark=square*]  table[x=h, y=spr_tissue] {figures/convergence_sphere.dat};
        \addplot[vizC, mark=triangle*, mark size=2.6pt]
                                      table[x=h, y=harmonic]   {figures/convergence_sphere.dat};
    \end{groupplot}
  \end{tikzpicture}

  \vspace{2pt}
  \pgfplotslegendfromname{convlegend}
  \caption{Interface error under mesh refinement for the three recovery rules, with interior nodes
    perturbed by a quarter of the local spacing. The error is the relative root-mean-square
    error at interface nodes, each tissue's value against the exact field on its own side. The
    SimNIBS nodal recovery overlaps nodal SPR. \Cref{tab:convergence} gives the fitted orders.}
  \label{fig:convergence}
\end{figure}
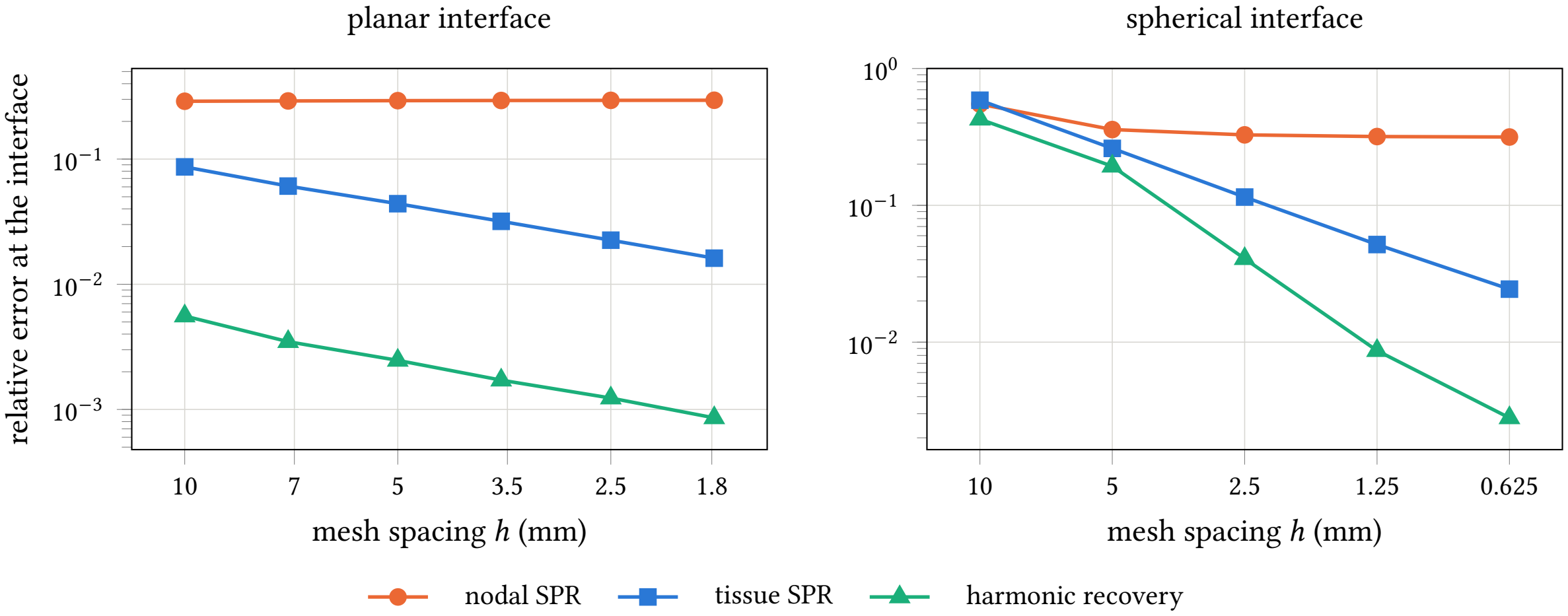

Perturbing the interior nodes, as the irregular elements of a head mesh do, lowered the order of
harmonic recovery at the planar interface to first order, that of the element field, and left the
orders at the spherical interface nearly unchanged (\cref{fig:convergence}). At a perturbation of a
quarter of the local spacing, harmonic recovery still had $8.7$ times lower interface error than
tissue SPR at the finest spherical mesh and $19$ times lower at the finest planar mesh. Over the
inner shell of the layered sphere, which tests the whole shell and not only the interface, it also
had the lowest error, half that of nodal SPR (\cref{app:convergence}).

The harmonic constraint made cubic fits usable on the half-ball patch at an interface.
Without it, $80\%$ of the cubic fits at spherical interface nodes failed the amplification bound and
fell back to quadratics; with it, none did. Fitting the potential instead of the field, constraining
the basis and raising the degree to cubic each reduced the spherical interface error, by factors of
$1.7$, $1.4$ and $3.6$ (\cref{app:ablation}).

\subsection{Interface-condition residual}
\label{sec:results:jump}

Harmonic recovery had the lowest normal-current residual in the head models, a
median of $0.071$ over the 400 pairs, against $0.079$ for tissue SPR and $0.11$ for nodal SPR
(\cref{app:residual}). Its tangential residual was slightly higher than that of tissue SPR, $0.028$
against $0.026$. The residual tracks the true error: on the manufactured problems it ordered the
three recovery rules as the true interface error did on all 18 planar meshes (six resolutions at
three perturbations) and on 14 of the 15 spherical ones.

The margin over tissue SPR, a median ratio of $1.1$ per placement, is smaller than on the
manufactured problems because head-model interfaces are faceted and often not locally flat. At flat
two-tissue interfaces the residual of harmonic recovery was $29\%$ lower than that of tissue SPR,
and at the least coherent interfaces, $14\%$ of the interface samples, it was $18\%$ higher.

Harmonic recovery thus had the lowest error at both interfaces with a known solution and the lowest
normal-current residual in the head models. We use it as the reference for the head models in what
follows.

\subsection{Effect on reported quantities in head models}
\label{sec:results:payoff}

Changing only the recovery rule changed the peak field by about half as much as conductivity
uncertainty does (\cref{fig:budget}). Tissue SPR and nodal SPR gave a peak a median of $1.8\%$ and
$2.3\%$ below that of harmonic recovery, against a median coefficient of variation of the peak of
$4.1\%$ over the conductivity prior. The larger of the two exceeds the
$2\%$ that \textcite{gomez2020accuracy} proposed as the limit for numerical error. The
element field reported an $11\%$ higher peak, about $2.7$ times the variation from conductivity.
The difference is systematic: nodal SPR and tissue SPR reported a lower peak than harmonic recovery
in 322 and 336 of the 400 pairs, and a larger focal volume.

\pgfplotstableread{figures/budget_refs.dat}\bgrefs
\pgfplotstableread{figures/budget_shift.dat}\bgshift
\pgfplotstableread{figures/budget_shift_refs.dat}\bgshiftrefs
\tikzset{
  bgrange/.style={vizaxis, line width=0.6pt},
  bgiqr/.style={vizaxis!55, line width=2.6pt},
}
\newcommand\bgref[4][0]{%
  \pgfplotstablegetelem{#3}{y}\of#2\let\bgy\pgfplotsretval
  \pgfplotstablegetelem{#3}{low}\of#2\let\bglo\pgfplotsretval
  \pgfplotstablegetelem{#3}{high}\of#2\let\bghi\pgfplotsretval
  \pgfplotstablegetelem{#3}{q1}\of#2\let\bgqa\pgfplotsretval
  \pgfplotstablegetelem{#3}{q3}\of#2\let\bgqb\pgfplotsretval
  \pgfplotstablegetelem{#3}{median}\of#2\let\bgmed\pgfplotsretval
  \edef\bgdraw{%
    \noexpand\draw[bgrange] (axis cs:\bglo,\bgy) -- (axis cs:\bghi,\bgy);
    \noexpand\ifx\noexpand\bgqa\noexpand\bgnan\noexpand\else
      \noexpand\draw[bgiqr] (axis cs:\bgqa,\bgy) -- (axis cs:\bgqb,\bgy);\noexpand\fi
    \noexpand\addplot[only marks, mark=*, mark size=1.8pt,
      mark options={fill=vizaxis, draw=white, line width=0.4pt}] coordinates {(\bgmed,\bgy)};
    \ifnum#1=1
      \noexpand\node[vizlabel, text=vizaxis, anchor=east, inner sep=2pt]
        at (axis cs:\bglo,\bgy) {#4};
    \else
      \noexpand\node[vizlabel, text=vizaxis, anchor=west, inner sep=2pt]
        at (axis cs:\bghi,\bgy) {#4};
    \fi}%
  \bgdraw
}
\def\bgnan{nan}
\newcommand\bgrule[4]{%
  \addplot[only marks, mark=#3, mark size=2.1pt, mark options={draw=#4, fill=#4, line width=0.7pt}]
    table[x=#2, y=y] {figures/budget_#1_higher.dat};
  \addplot[only marks, mark=#3, mark size=2.1pt, mark options={draw=#4, fill=white, line width=0.7pt}]
    table[x=#2, y=y] {figures/budget_#1_lower.dat};
}
\pgfplotsset{
  bgaxis/.style={
    scale only axis,
    axis y line=none, axis x line*=bottom,
    axis line style={vizaxis, line width=0.5pt},
    tick style={vizaxis, line width=0.5pt}, tick align=outside,
    xmajorgrids=true, grid style={vizgrid, line width=0.3pt},
    label style={font=\small}, tick label style={font=\footnotesize},
    clip=false,
  },
}
\begin{figure}[H]
  \centering
  \begin{tikzpicture}[panel/.style={font=\small, anchor=south west, inner sep=0pt}]
    \begin{axis}[
      bgaxis, xmode=log, name=quantities, width=7.4cm, height=6.2cm,
      xmin=1e-3, xmax=30, ymin=0.2, ymax=6.15,
      xtick={1e-3,1e-1,1e1}, xticklabels={0.001,0.1,10},
      minor xtick={1e-2,1,1e2},
      xlabel={relative change (\%)},
    ]
      \node[vizlabel, font=\footnotesize, anchor=south west, inner sep=1pt]
        at (axis cs:1e-3,5.9) {peak $\lvert\bm{E}\rvert$};
      \node[vizlabel, font=\footnotesize, anchor=south west, inner sep=1pt]
        at (axis cs:1e-3,4.7) {99.9th percentile};
      \node[vizlabel, font=\footnotesize, anchor=south west, inner sep=1pt]
        at (axis cs:1e-3,3.3) {ROI mean};
      \node[vizlabel, font=\footnotesize, anchor=south west, inner sep=1pt]
        at (axis cs:1e-3,1.1) {focality};
      \bgref\bgrefs{0}{conductivity}
      \bgref\bgrefs{1}{conductivity}
      \bgref\bgrefs{2}{conductivity}
      \bgref\bgrefs{3}{conductivity}
      \bgref\bgrefs{4}{mesh}
      \bgref\bgrefs{5}{code}
      \bgrule{raw}{magnitude}{square*}{vizink}
      \bgrule{spr_global}{magnitude}{*}{vizB}
      \bgrule{spr_tissue}{magnitude}{diamond*}{vizA}
    \end{axis}

    \begin{axis}[
      bgaxis, xmode=log, name=shifts, width=4.4cm, height=2.6cm,
      at={($(quantities.north east)+(1.6cm,0)$)}, anchor=north west,
      xmin=0.1, xmax=10, ymin=0.2, ymax=2.75,
      xtick={0.1,1,10}, xticklabels={0.1,1,10},
      xlabel={shift (mm)},
    ]
      \draw[vizaxis, line width=0.6pt, dash pattern=on 1pt off 1.5pt]
        (axis cs:1.43,1.75) -- (axis cs:1.43,2.75)
        node[vizlabel, text=vizaxis, anchor=south] {edge length};
      \node[vizlabel, font=\footnotesize, anchor=south west, inner sep=1pt]
        at (axis cs:0.1,2.5) {peak location};
      \node[vizlabel, font=\footnotesize, anchor=south west, inner sep=1pt]
        at (axis cs:0.1,1.1) {center of gravity};
      \bgref\bgshiftrefs{0}{conductivity}
      \foreach \row/\mark/\col in {0/square*/vizink, 1/*/vizB, 2/diamond*/vizA,
                                   3/square*/vizink, 4/*/vizB, 5/diamond*/vizA} {
        \pgfplotstablegetelem{\row}{y}\of\bgshift\let\sy\pgfplotsretval
        \pgfplotstablegetelem{\row}{low}\of\bgshift\let\slo\pgfplotsretval
        \pgfplotstablegetelem{\row}{high}\of\bgshift\let\shi\pgfplotsretval
        \pgfplotstablegetelem{\row}{median}\of\bgshift\let\smed\pgfplotsretval
        \edef\sdraw{%
          \noexpand\draw[\col, line width=0.7pt] (axis cs:\slo,\sy) -- (axis cs:\shi,\sy);
          \noexpand\addplot[only marks, mark=\mark, mark size=2.1pt,
            mark options={draw=\col, fill=\col}] coordinates {(\smed,\sy)};}%
        \sdraw
      }
    \end{axis}

    \begin{scope}[shift={($(shifts.south west)+(0.1cm,-1.6cm)$)}]
      \foreach \i/\mark/\col/\name in {0/square*/vizink/element field,
                                       1/*/vizB/nodal SPR,
                                       2/diamond*/vizA/tissue SPR} {
        \node[vizlabel, font=\footnotesize, anchor=west] at (0.25, -0.4*\i) {\name};
        \edef\lmark{\noexpand\path[draw=\col, fill=\col, line width=0.7pt]
          plot[only marks, mark=\mark, mark size=2.1pt] coordinates {(0.05, -0.4*\i)};}%
        \lmark
      }
      \node[vizlabel, font={\footnotesize\hyphenpenalty=10000}, anchor=north west, align=left,
            text width=4.4cm,
            inner sep=0pt]
        at (-0.05, -1.05) {In (a), filled marks lie above harmonic recovery and open marks
        below. Gray: median, interquartile range and range of a reference.};
    \end{scope}

    \path let \p1 = (quantities.north west), \p2 = (shifts.north west) in
      coordinate (titles) at (\x1, {max(\y1, \y2) + 0.75cm});
    \node[panel] at (titles) {(a) reported magnitudes};
    \node[panel] at (shifts.west |- titles) {(b) reported locations};
  \end{tikzpicture}
  \caption{Change in reported gray-matter quantities caused by the recovery rule, beside other sources of
    variation. \textbf{(a)} Median relative change from harmonic recovery over 400
    subject-target pairs; filled marks lie above harmonic recovery and open marks below. Gray
    bars are the coefficient of variation over 500 conductivity draws on the same pairs and, for the
    region-of-interest (ROI) mean, the effect of mesh resolution and the difference between cuNIBS and SimNIBS.
    \textbf{(b)} Median shift of the peak location and the center of gravity, with 95\%
    intervals from resampling subjects. The gray bar is the spread of the center of gravity over
    conductivity draws and the dotted line the median edge length.}
  \label{fig:budget}
\end{figure}
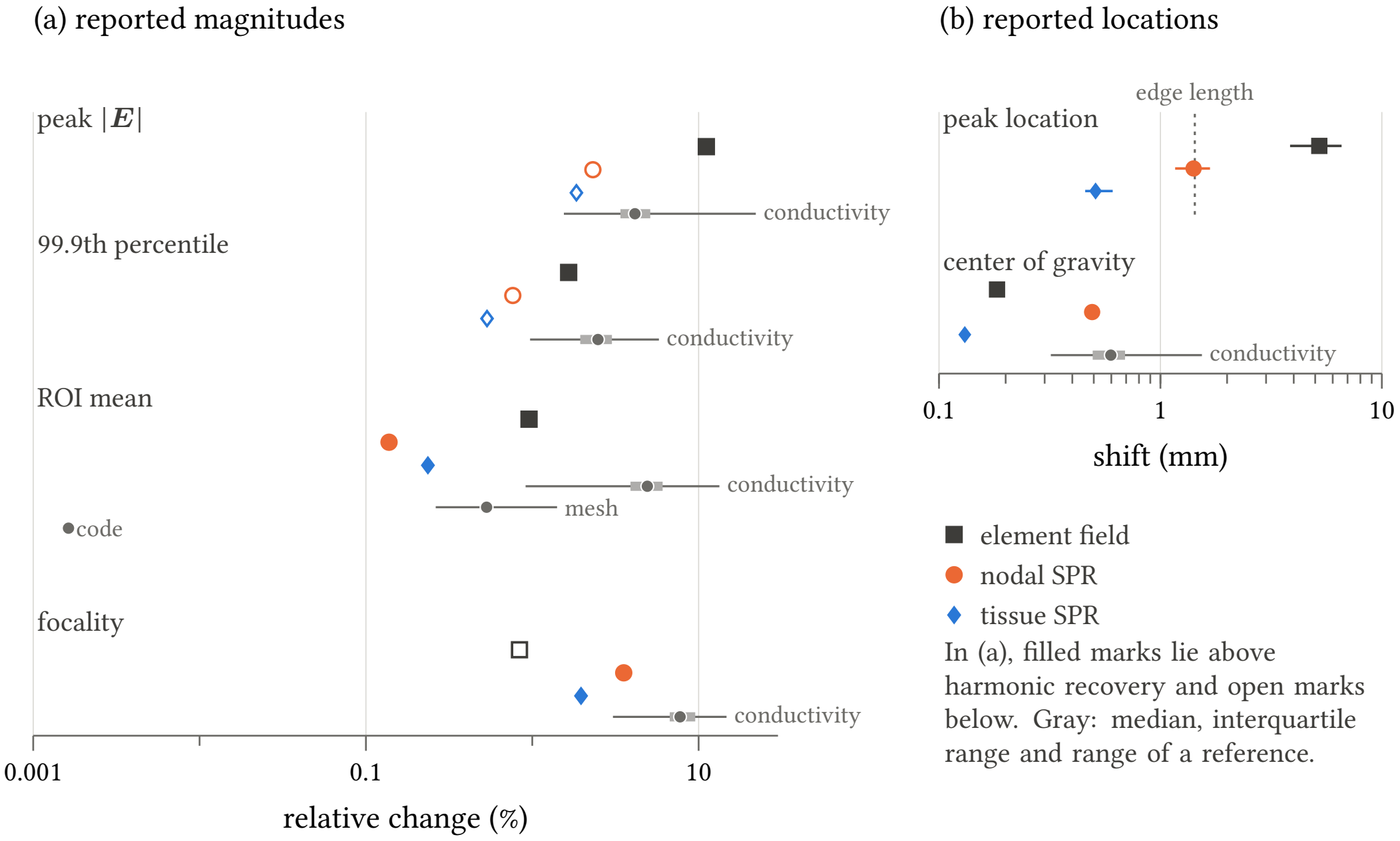

Quantities that average over many elements changed less than conductivity uncertainty changes them
(\cref{tab:payoff}). Among the recovered fields, the ROI mean changed by at most $0.24\%$, against a
median coefficient of variation of $4.9\%$ over the conductivity prior, and the $99.9$th percentile
by at most $0.76\%$ against $2.5\%$. Focality changed by $2.0\%$ to $3.6\%$ against $7.7\%$, and
the center of gravity moved by $0.1$ to $0.5\,\mathrm{mm}$, within the $0.60\,\mathrm{mm}$ by which
it moved over the conductivity draws. The element field differed more. Its ROI mean was $0.96\%$
above that of harmonic recovery, more than the $0.53\%$ change from the finest to the standard mesh
and 590 times the difference between cuNIBS and SimNIBS (\cref{fig:budget}).

The rule moved the location of the peak more than any averaged quantity. The median displacement
from the harmonic peak was $0.51\,\mathrm{mm}$ for tissue SPR, $1.4\,\mathrm{mm}$ for nodal SPR and
$5.2\,\mathrm{mm}$ for the element field (\cref{fig:displacement}a). For the SPR rules the typical
move is to a neighboring element, since the median gray-matter edge is $1.4\,\mathrm{mm}$. No
bootstrap interval of a median displacement contained zero. In 39 pairs for tissue SPR, 52 for
nodal SPR and 129 for the element field, the peak moved more than $10\,\mathrm{mm}$, to a different
part of the cortex. For the SPR rules these were mostly moves between two maxima of similar strength: at
the peak of tissue SPR and of nodal SPR, the field of harmonic recovery was a median $2.7\%$ and
$5.9\%$ below its own peak. At the peak of the element field it was $23\%$ below, a maximum that
only the element field reports. In the pair of \cref{fig:displacement}b, the peak of nodal SPR lay
$31\,\mathrm{mm}$ from the harmonic peak.

\input{figures/overview_colormaps}
\pgfplotstableread{figures/displacement_head.dat}\dphead
\pgfplotstablegetelem{0}{xmin}\of\dphead\let\dpxmin\pgfplotsretval
\pgfplotstablegetelem{0}{xmax}\of\dphead\let\dpxmax\pgfplotsretval
\pgfplotstablegetelem{0}{ymin}\of\dphead\let\dpymin\pgfplotsretval
\pgfplotstablegetelem{0}{ymax}\of\dphead\let\dpymax\pgfplotsretval
\pgfplotstablegetelem{0}{field_max}\of\dphead\let\dpfmax\pgfplotsretval
\pgfplotstableread{figures/displacement_peaks.dat}\dppeaks
\pgfplotstablegetelem{1}{x}\of\dppeaks\let\dpgx\pgfplotsretval
\pgfplotstablegetelem{1}{y}\of\dppeaks\let\dpgy\pgfplotsretval
\pgfplotstablegetelem{3}{x}\of\dppeaks\let\dphx\pgfplotsretval
\pgfplotstablegetelem{3}{y}\of\dppeaks\let\dphy\pgfplotsretval
\begin{figure}[H]
  \centering
  \begin{tikzpicture}[panel/.style={font=\small, anchor=south west, inner sep=0pt}]
    \begin{axis}[
      name=share, scale only axis, width=5.6cm, height=4.4cm,
      xmode=log, xmin=0.1, xmax=100, ymin=0, ymax=1,
      xtick={0.1,1,10,100}, xticklabels={0.1,1,10,100},
      ytick={0,0.25,0.5,0.75,1}, yticklabels={0,25,50,75,100},
      xlabel={displacement $d$ (mm)},
      ylabel={pairs with displacement $> d$ (\%)},
      grid=major, grid style={vizgrid, line width=0.3pt},
      axis lines*=left, axis line style={vizaxis, line width=0.5pt},
      tick style={vizaxis, line width=0.5pt}, tick align=outside,
      label style={font=\small}, tick label style={font=\footnotesize},
      clip=false,
    ]
      \draw[vizaxis, line width=0.6pt, dash pattern=on 1pt off 1.5pt]
        (axis cs:1.43,0) -- (axis cs:1.43,1);
      \draw[vizaxis, line width=0.6pt, dash pattern=on 3pt off 2pt]
        (axis cs:10,0) -- (axis cs:10,1);
      \node[vizlabel, anchor=south] at (axis cs:1.43,1) {edge length};
      \node[vizlabel, anchor=south] at (axis cs:10,1) {10\,mm};

      \addplot[vizink, line width=0.9pt, dash pattern=on 4pt off 1.5pt, const plot]
        table[x=d, y=share] {figures/displacement_raw.dat};
      \addplot[vizB, line width=0.9pt, const plot]
        table[x=d, y=share] {figures/displacement_spr_global.dat};
      \addplot[vizA, line width=0.9pt, dash pattern=on 1.2pt off 1.2pt, const plot]
        table[x=d, y=share] {figures/displacement_spr_tissue.dat};

      \draw[vizink, line width=0.9pt, dash pattern=on 4pt off 1.5pt]
        (axis cs:16,0.93) -- (axis cs:30,0.93)
        node[vizlabel, anchor=west, text=vizink] {element field};
      \draw[vizB, line width=0.9pt] (axis cs:16,0.83) -- (axis cs:30,0.83)
        node[vizlabel, anchor=west, text=vizB!80!black] {nodal SPR};
      \draw[vizA, line width=0.9pt, dash pattern=on 1.2pt off 1.2pt]
        (axis cs:16,0.73) -- (axis cs:30,0.73)
        node[vizlabel, anchor=west, text=vizA!80!black] {tissue SPR};
    \end{axis}

    \begin{axis}[
      name=head,
      at={($(share.south east)+(1.9cm,0)$)}, anchor=south west,
      width=6.8cm, scale only axis, hide axis, enlargelimits=false,
      axis equal image, clip=false,
      xmin=\dpxmin, xmax=\dpxmax, ymin=\dpymin, ymax=\dpymax,
      colormap name=mapsfield, point meta min=0, point meta max=\dpfmax,
      colorbar horizontal,
      colorbar style={
        hide x axis=false, hide y axis=false, axis lines=box, axis equal image=false,
        height=0.16cm, width=3.6cm, at={(0.5,-0.08)}, anchor=north,
        axis line style={vizaxis, line width=0.4pt},
        tick style={vizaxis, line width=0.4pt}, major tick length=2pt,
        tick label style={font=\footnotesize, /pgf/number format/fixed},
        xtick={0,0.5,1}, xlabel={$\lvert\bm{E}\rvert$, harmonic recovery (V/m)},
        xlabel style={font=\footnotesize, yshift=3pt},
      },
    ]
      \addplot graphics[xmin=\dpxmin, xmax=\dpxmax, ymin=\dpymin, ymax=\dpymax]
        {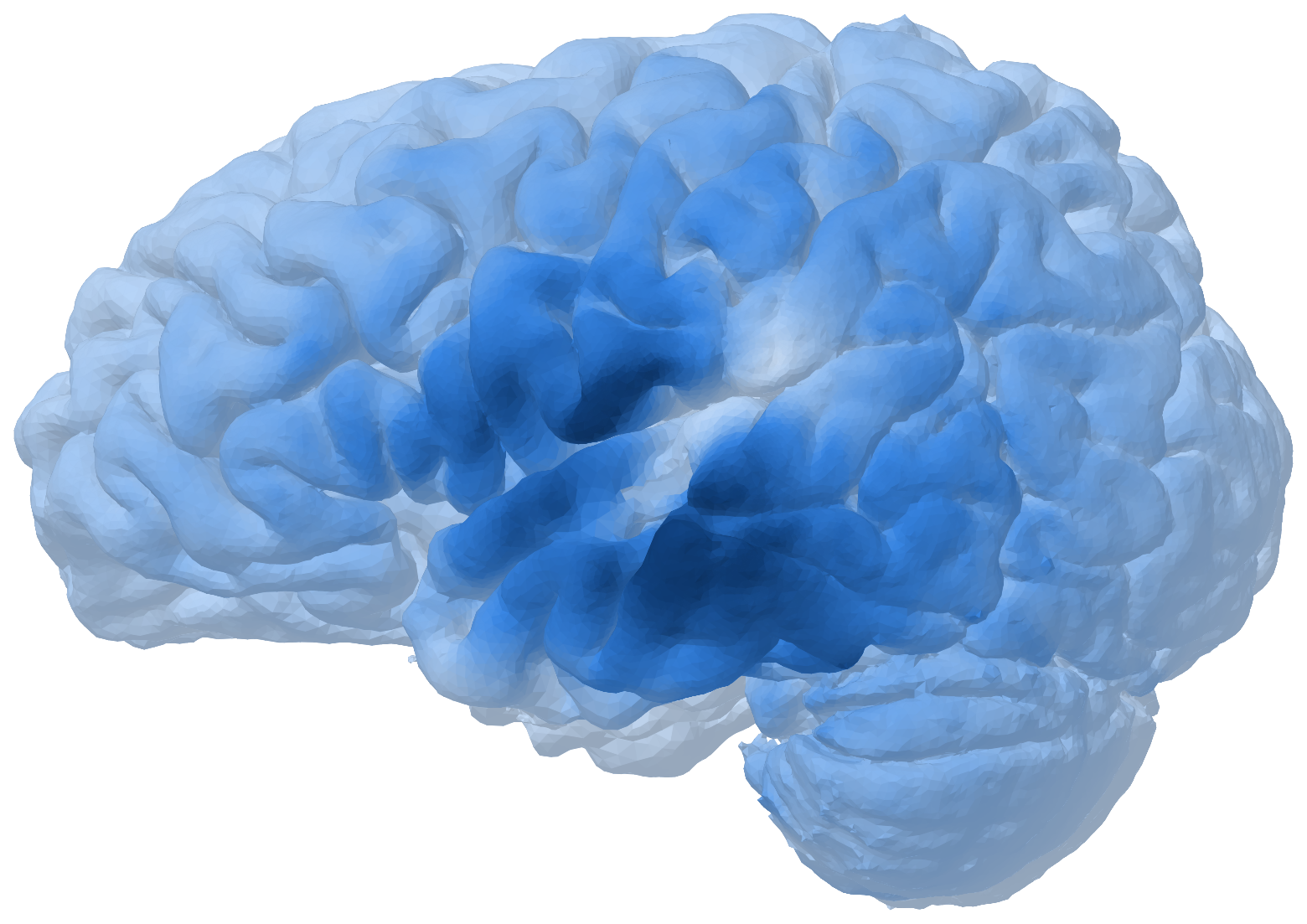};
      \draw[white, line width=1.7pt] (axis cs:\dphx,\dphy) circle[radius=4pt];
      \draw[vizink, line width=0.7pt] (axis cs:\dphx,\dphy) circle[radius=4pt];
      \fill[white] (axis cs:\dpgx,\dpgy) circle[radius=2.8pt];
      \fill[vizink] (axis cs:\dpgx,\dpgy) circle[radius=2.1pt];
      \node[vizlabel, font=\footnotesize, anchor=south east, fill=white, fill opacity=0.85,
            text opacity=1, inner sep=1.5pt]
        at ($(axis cs:\dphx,\dphy)+(-4pt,4pt)$) {harmonic recovery};
      \node[vizlabel, font=\footnotesize, anchor=north west, fill=white, fill opacity=0.85,
            text opacity=1, inner sep=1.5pt]
        at ($(axis cs:\dpgx,\dpgy)+(4pt,-4pt)$) {nodal SPR};
    \end{axis}

    \path let \p1 = (share.north west), \p2 = (head.north west) in
      coordinate (titles) at (\x1, {max(\y1, \y2) + 0.45cm});
    \node[panel] at ([xshift=-1.2cm]titles) {(a) peak displacement from harmonic recovery};
    \node[panel] at (head.west |- titles) {(b) one pair};
  \end{tikzpicture}
  \caption{Distance between the peaks reported under different recovery rules. \textbf{(a)} Share of the
    400 subject-target pairs in which a rule's peak lies more than $d$ from the peak under
    harmonic recovery. Dotted and dashed lines mark the median edge length ($1.4\,\mathrm{mm}$)
    and $10\,\mathrm{mm}$. \textbf{(b)} One pair at T7, with the cortex colored by field
    strength under harmonic recovery, the harmonic peak (open circle) and the nodal SPR peak
    $30.9\,\mathrm{mm}$ away (filled circle).}
  \label{fig:displacement}
\end{figure}
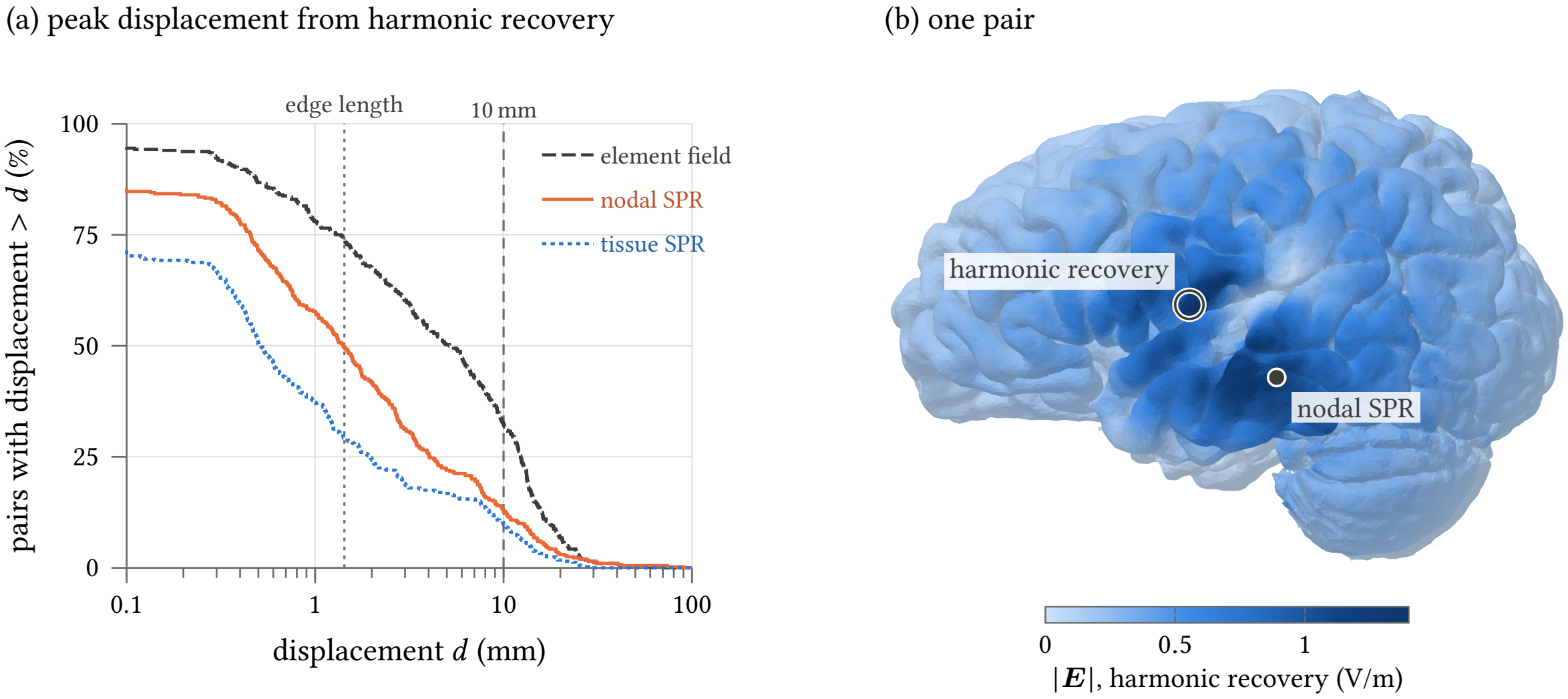

The effect did not depend on the coil. Over the 25 database coils, the median displacements of the
two SPR rules agreed with those of the C-B70 within their bootstrap uncertainty, and the order of
the rules held for every coil (\cref{app:payoff}). Only the element field varied with the coil,
with median displacements from $2.0$ to $22\,\mathrm{mm}$.

Harmonic recovery added little to the cost of a placement. Its operator was built once per head
model, in $29\,\mathrm{ms}$, and occupied $0.95\,\mathrm{GiB}$ for a $4.8$M-element head. Applying
it added $0.86\,\mathrm{ms}$, $4\%$ of the $20\,\mathrm{ms}$ cost of one placement, on an RTX 5070 Ti, and
$0.3\,\mathrm{ms}$ on an H100.

\subsection{Where the rules disagree}
\label{sec:results:location}

The rules disagree at the boundary between gray matter and CSF, which almost every gray-matter
element touches (\cref{fig:overview}b). Across the 100 head models, a median $92\%$ of gray-matter
tetrahedra had a node on an interface. Of the 400 harmonic peaks, 373 lay at a node where the
conductivities of the adjoining tissues differed by a factor of 5 to 20, which brackets the ratio
of $6.0$ between CSF and gray matter.

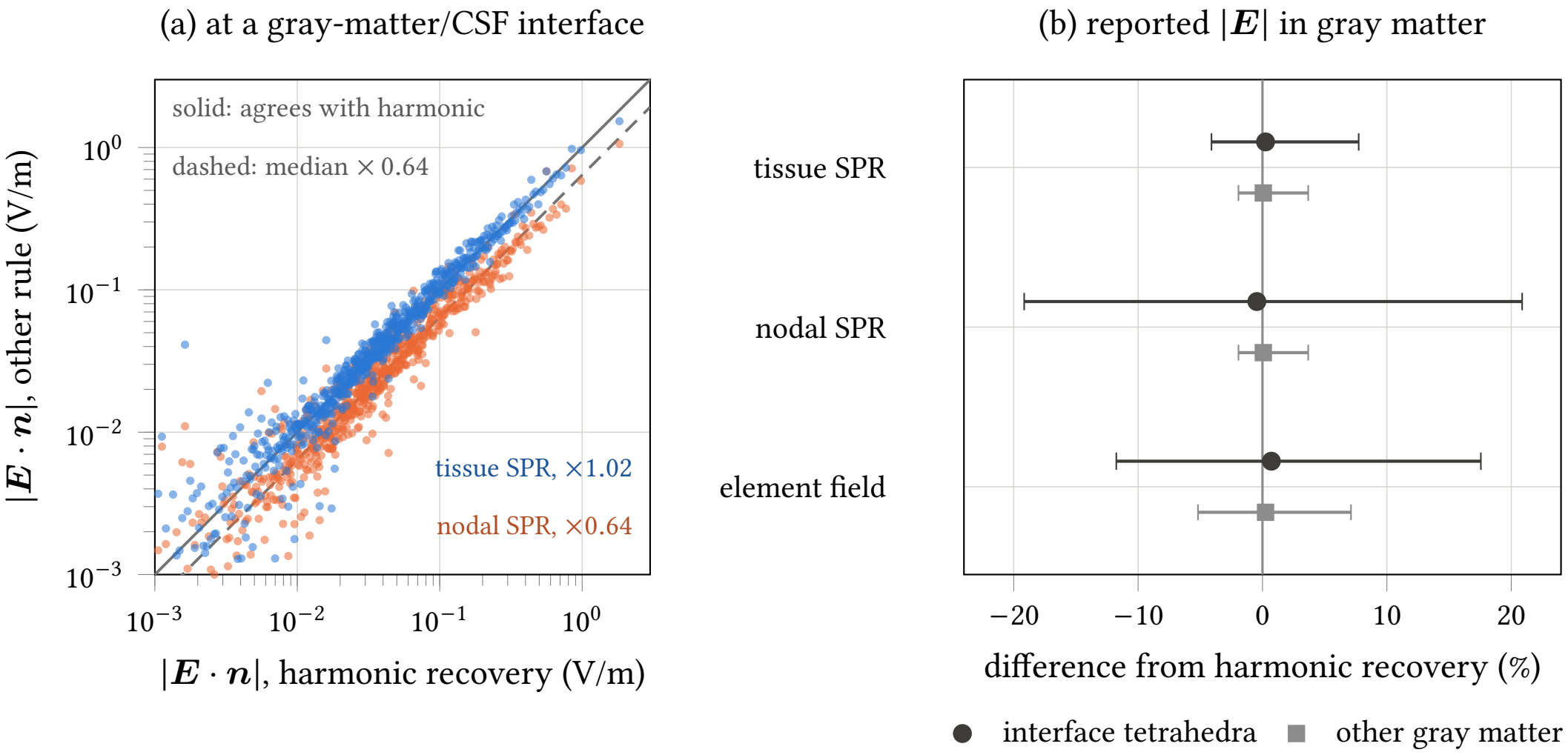
\begin{figure}[H]
  \centering
  \begin{tikzpicture}
    \begin{groupplot}[
      group style={group size=2 by 1, horizontal sep=2.8cm},
      height=6.0cm,
      grid=major, grid style={vizgrid, line width=0.3pt},
      tick align=outside, tick pos=left,
      label style={font=\small}, tick label style={font=\footnotesize},
      title style={font=\small},
    ]
      \nextgroupplot[
        width=0.44\textwidth,
        title={(a) at a gray-matter/CSF interface},
        xmode=log, ymode=log,
        xlabel={$\lvert\bm{E}\cdot\bm{n}\rvert$, harmonic recovery (V/m)},
        ylabel={$\lvert\bm{E}\cdot\bm{n}\rvert$, other rule (V/m)},
        xmin=1e-3, xmax=3, ymin=1e-3, ymax=3,
        xtick={1e-3,1e-2,1e-1,1}, ytick={1e-3,1e-2,1e-1,1},
        axis equal image,
      ]
        \addplot[black!55, line width=0.7pt, domain=1e-3:3, samples=2, no marks] {x};
        \addplot[black!55, dash pattern=on 4pt off 2.5pt, line width=0.7pt,
                 domain=1e-3:3, samples=2, no marks] {0.641*x};

        \addplot[only marks, mark=*, mark size=0.85pt,
                 mark options={draw=vizB, fill=vizB, fill opacity=0.55, draw opacity=0.55}]
          table[x=gm_harmonic, y=gm_spr_global] {figures/interface_normal.dat};
        \addplot[only marks, mark=*, mark size=0.85pt,
                 mark options={draw=vizA, fill=vizA, fill opacity=0.55, draw opacity=0.55}]
          table[x=gm_harmonic, y=gm_spr_tissue] {figures/interface_normal.dat};

        \node[anchor=north west, font=\scriptsize, black!65, inner sep=2pt]
          at (axis cs:1.15e-3,2.6) {solid: agrees with harmonic};
        \node[anchor=north west, font=\scriptsize, black!65, inner sep=2pt]
          at (axis cs:1.15e-3,1.0) {dashed: median $\times\,0.64$};
        \node[anchor=south east, font=\scriptsize, vizA!70!black, inner sep=2pt]
          at (axis cs:2.6,4.0e-3) {tissue SPR, $\times 1.02$};
        \node[anchor=north east, font=\scriptsize, vizB!75!black, inner sep=2pt]
          at (axis cs:2.6,3.0e-3) {nodal SPR, $\times 0.64$};

      \nextgroupplot[
        width=0.40\textwidth,
        title={(b) reported $\lvert\bm{E}\rvert$ in gray matter},
        xlabel={difference from harmonic recovery (\%)},
        xmin=-24, xmax=24, ymin=-0.55, ymax=2.55,
        xtick={-20,-10,0,10,20},
        ytick={0,1,2}, yticklabels={element field, nodal SPR, tissue SPR},
        ytick style={draw=none}, yticklabel style={anchor=east, xshift=-12pt},
        legend style={font=\footnotesize, draw=none, fill=none, at={(0.5,-0.26)},
                      anchor=north, legend columns=2, cells={anchor=west}, column sep=6pt},
      ]
        \draw[black!45, line width=0.6pt] (axis cs:0,-0.55) -- (axis cs:0,2.55);
        \addplot[vizink, only marks, mark=*, mark size=2.2pt,
                 error bars/.cd, x dir=both, x explicit,
                 error bar style={vizink, line width=0.8pt}]
          table[x=med_if, y=y_if, x error minus expr=\thisrow{med_if}-\thisrow{p5_if},
                x error plus expr=\thisrow{p95_if}-\thisrow{med_if}]
          {figures/interface_effect.dat};
        \addlegendentry{interface tetrahedra}
        \addplot[black!45, only marks, mark=square*, mark size=2.0pt,
                 error bars/.cd, x dir=both, x explicit,
                 error bar style={black!45, line width=0.8pt}]
          table[x=med_in, y=y_in, x error minus expr=\thisrow{med_in}-\thisrow{p5_in},
                x error plus expr=\thisrow{p95_in}-\thisrow{med_in}]
          {figures/interface_effect.dat};
        \addlegendentry{other gray matter}
    \end{groupplot}
  \end{tikzpicture}
  \caption{Recovery rules at the boundary between gray matter and cerebrospinal fluid (CSF) in one subject-target pair
  at C3. \textbf{(a)} Magnitude of the normal field component on the gray-matter side at interface
  nodes, under nodal SPR and tissue SPR against harmonic recovery. \textbf{(b)} Difference in the
  reported field strength from harmonic recovery for gray-matter tetrahedra with an interface node
  and for the other gray-matter tetrahedra. Markers are medians and bars span the 5th to 95th
  percentiles.}
  \label{fig:interface}
\end{figure}

Away from interfaces the rules agreed. In the pair of \cref{fig:interface}, the field strength of
both SPR rules was within $-1.9\%$ and $+3.7\%$ of harmonic recovery in $90\%$ of the gray-matter
tetrahedra without an interface node, while in interface tetrahedra nodal SPR ranged from $-19\%$
to $+21\%$. The cause is the jump in the normal field. At a gray-matter node on the CSF boundary,
nodal SPR stores one value for both tissues. Its normal component was a median $0.64$ of the
gray-matter value of harmonic recovery and $2.1$ times its CSF value. Tissue SPR, which keeps a
value for each tissue, gave $1.02$ times the gray-matter value (\cref{fig:interface}a).

The same jump appears on the cortical surface, where surface-based studies read the normal
component. On the outer gray-matter surface near the peak of this pair, the normal component of
nodal SPR was a median $0.63$ of that of harmonic recovery, and that of tissue SPR $1.01$ times it
(\cref{fig:surface}).

\input{figures/overview_colormaps}
\pgfplotstableread{figures/surface_frame.dat}\sfframe
\pgfplotstablegetelem{0}{half}\of\sfframe\let\sfhalf\pgfplotsretval
\pgfplotstablegetelem{0}{field_max}\of\sfframe\let\sffmax\pgfplotsretval
\pgfplotstablegetelem{0}{diff_lim}\of\sfframe\let\sfdlim\pgfplotsretval
\pgfmathsetmacro\sfneg{-\sfhalf}
\pgfmathsetmacro\sfdneg{-\sfdlim}
\begin{figure}[H]
  \centering
  \begin{tikzpicture}
    \pgfplotsset{
      sfmap/.style={scale only axis, hide axis, enlargelimits=false, axis equal image,
                    width=4.3cm, height=4.3cm, clip=false,
                    xmin=\sfneg, xmax=\sfhalf, ymin=\sfneg, ymax=\sfhalf,
                    title style={font=\small, yshift=-0.5ex}},
      sfbar/.style={
        colorbar horizontal,
        colorbar style={
          hide x axis=false, hide y axis=false, axis lines=box, axis equal image=false,
          height=0.16cm, anchor=north,
          axis line style={vizaxis, line width=0.4pt},
          tick style={vizaxis, line width=0.4pt}, major tick length=2pt,
          tick label style={font=\footnotesize, /pgf/number format/fixed},
          xlabel style={font=\footnotesize, yshift=3pt},
        },
      },
    }
    \begin{axis}[sfmap, sfbar, name=harm, title={(a) harmonic recovery},
                 colormap name=mapsfield, point meta min=0, point meta max=\sffmax,
                 colorbar style={width=3.6cm, at={(0.5,-0.05)}, xtick={0,0.5,1,1.5},
                                 xlabel={$\lvert\bm{E}\cdot\bm{n}\rvert$ (V/m)}}]
      \addplot graphics[xmin=\sfneg, xmax=\sfhalf, ymin=\sfneg, ymax=\sfhalf]
        {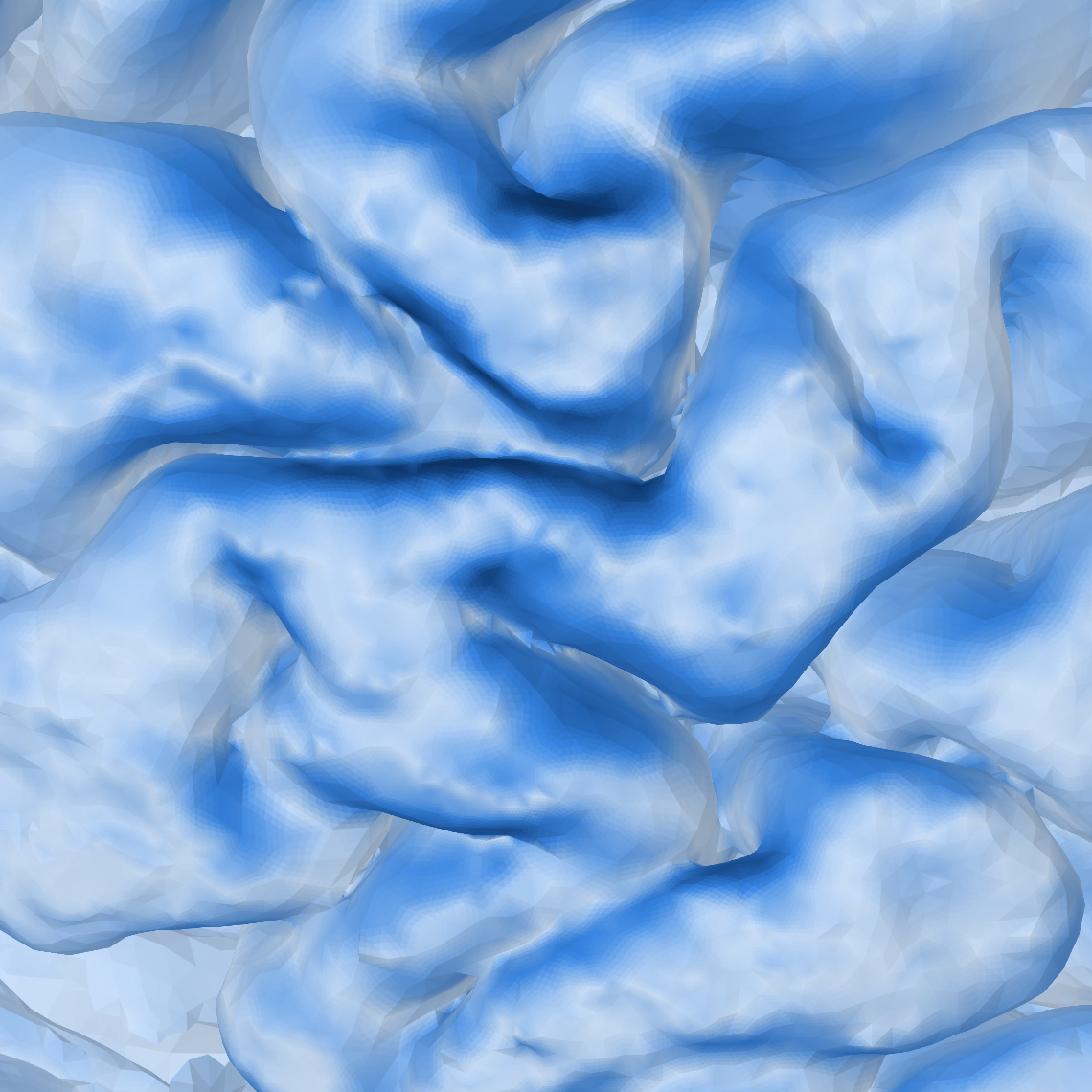};
      \draw[white, line width=2.4pt] (axis cs:\sfneg+3,\sfneg+3) -- (axis cs:\sfneg+13,\sfneg+3);
      \draw[vizink, line width=1.0pt] (axis cs:\sfneg+3,\sfneg+3) -- (axis cs:\sfneg+13,\sfneg+3)
        node[midway, above, vizlabel, font=\footnotesize, fill=white, fill opacity=0.8,
             text opacity=1, inner sep=1pt] {10\,mm};
    \end{axis}
    \begin{axis}[sfmap, name=global, title={(b) nodal SPR},
                 at={($(harm.east)+(0.35cm,0)$)}, anchor=west]
      \addplot graphics[xmin=\sfneg, xmax=\sfhalf, ymin=\sfneg, ymax=\sfhalf]
        {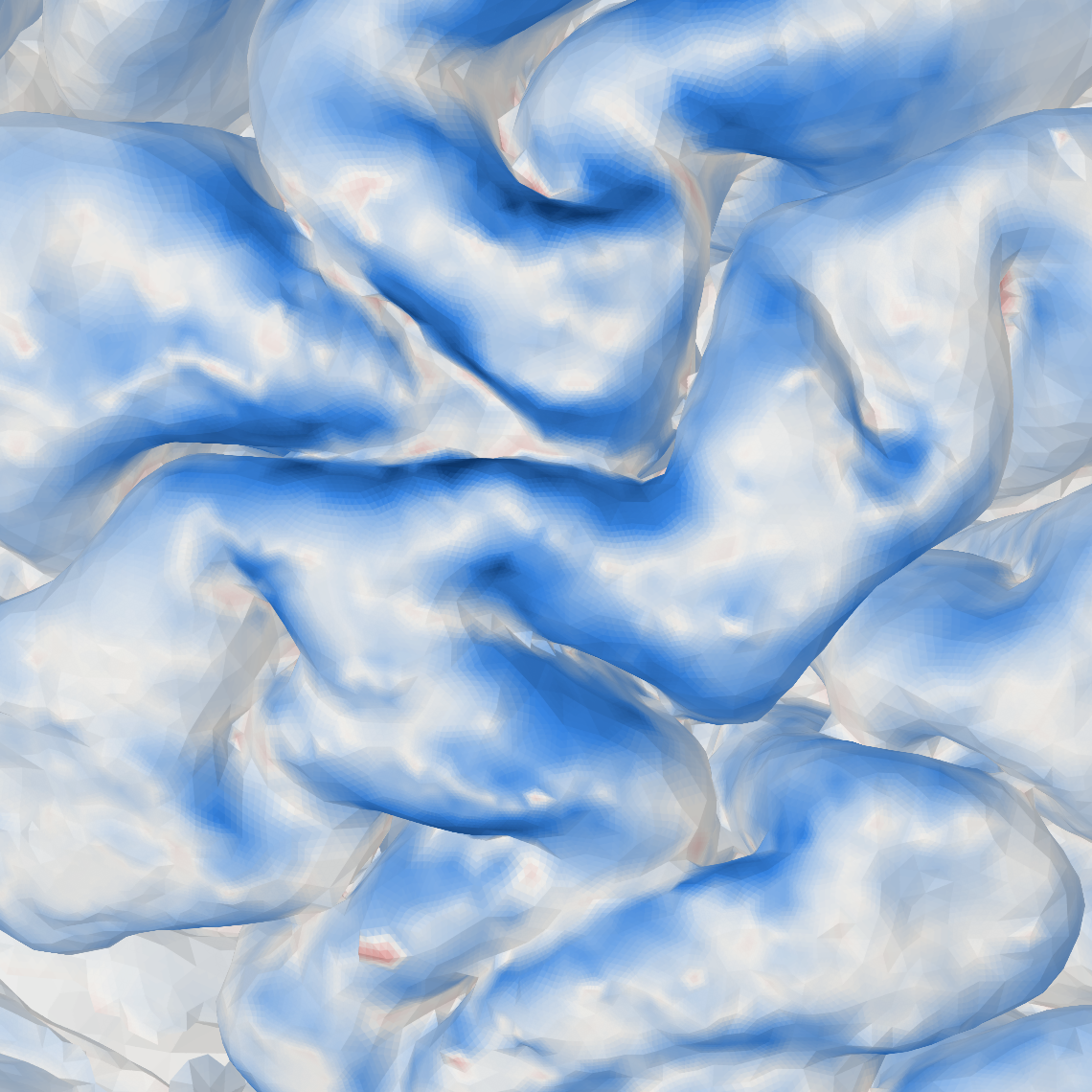};
    \end{axis}
    \begin{axis}[sfmap, sfbar, name=tissue, title={(c) tissue SPR},
                 at={($(global.east)+(0.35cm,0)$)}, anchor=west,
                 colormap name=mapsdiff, point meta min=\sfdneg, point meta max=\sfdlim,
                 colorbar style={width=5.0cm, at={(-0.04,-0.05)}, xtick={-40,-20,0,20,40},
                                 xlabel={difference from (a), \% of its maximum}}]
      \addplot graphics[xmin=\sfneg, xmax=\sfhalf, ymin=\sfneg, ymax=\sfhalf]
        {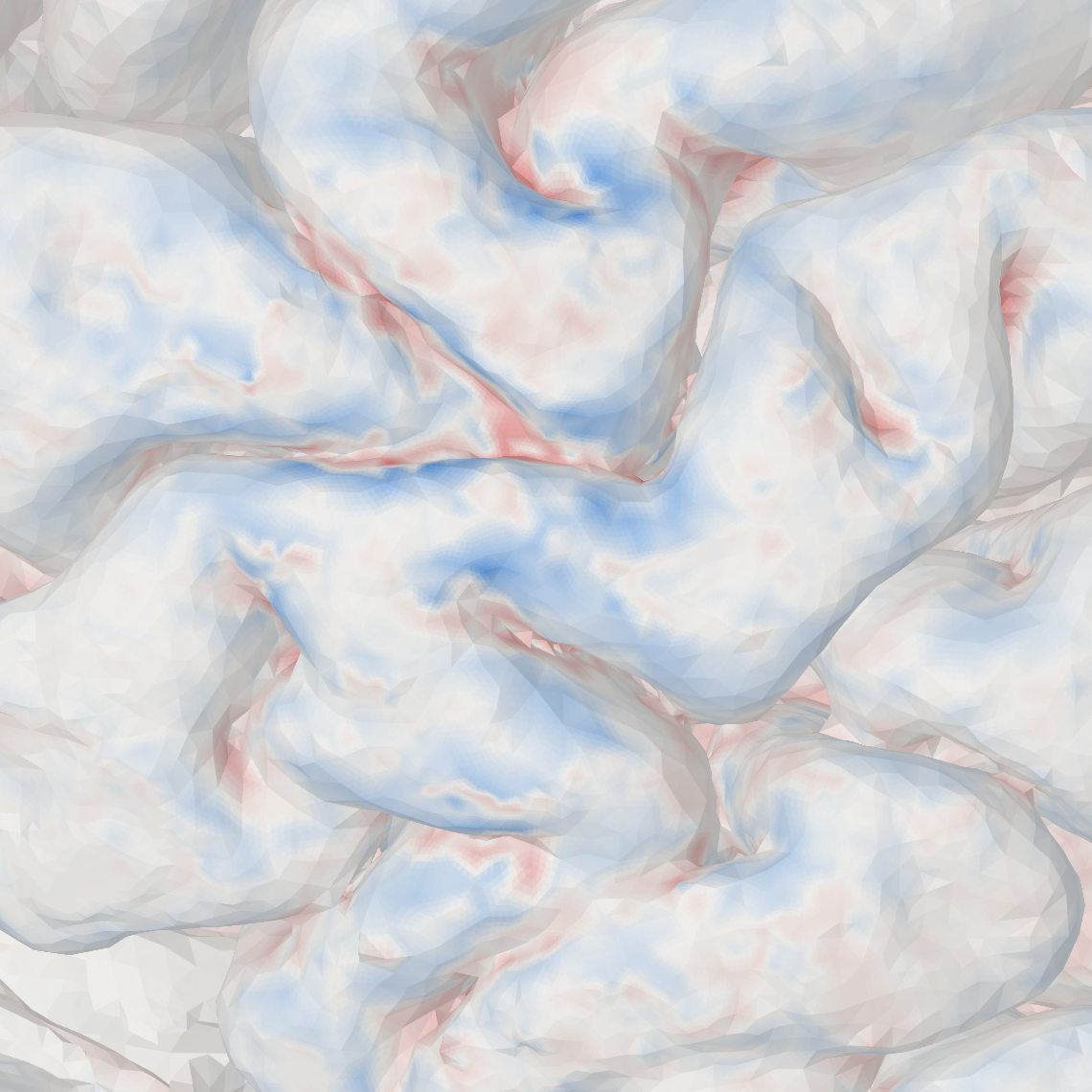};
    \end{axis}
  \end{tikzpicture}
  \caption{Normal component of the field on the outer gray-matter surface around the peak, for one
    subject-target pair at C3, viewed along the coil axis. \textbf{(a)} Harmonic recovery.
    \textbf{(b)} Nodal SPR and \textbf{(c)} tissue SPR as differences from (a), in percent of
    the largest value in (a), $1.83\,\mathrm{V/m}$. Values are the recovered field on the
    gray-matter side.}
  \label{fig:surface}
\end{figure}

On the middle gray-matter surface the rule changed the peak about half as much as in the volume.
Tissue SPR, the SimNIBS default on this surface, and nodal SPR gave a peak a median of $0.95\%$ and
$1.1\%$ below that of harmonic recovery, lower in 321 and 313 of the 400 pairs, and the element
field one $7.9\%$ above it. The $99.9$th percentile changed by at most $1.5\%$. The SPR peaks
moved by a median of $0.74$ and $0.84\,\mathrm{mm}$, and by more than $10\,\mathrm{mm}$ in 19 and
30 pairs. Although $96\%$ of the surface vertices lay in a tetrahedron with an interface node, the
normal component near the peak was within $1.3\%$ of that of harmonic recovery under every rule,
against $0.63$ for nodal SPR on the outer surface in the pair of \cref{fig:surface}.

\section{Discussion}
\label{sec:discussion}

\subsection{Implications for reporting}
\label{sec:discussion:reporting}

For the peak field, the recovery rule is a modeling choice with about half the effect of
conductivity uncertainty. The SPR rules changed the peak by about half of its coefficient of
variation over the conductivity prior, and moved its location by a median of $0.5$ and
$1.4\,\mathrm{mm}$. Unlike conductivity uncertainty, the difference is systematic: nodal SPR and
tissue SPR report a lower peak than harmonic recovery in most heads, so it does not average out
over a group. Quantities that average over many elements change less with the rule than with
conductivity uncertainty. Based on these results we recommend:
\begin{enumerate}[label=\arabic*.,itemsep=2pt,topsep=3pt]
  \item Report the recovery rule with any peak value, peak location or surface map. The peak moved
        by a median of up to $1.4\,\mathrm{mm}$ between recovered fields, and by more than
        $10\,\mathrm{mm}$ in up to one pair in eight.
  \item Where the rule cannot be chosen or stated, report the center of gravity, a high percentile
        such as the $99.9$th, or an ROI mean, which changed by less than $2\%$ and
        $0.5\,\mathrm{mm}$ between rules.
  \item For maps and outcome measures on the outer gray-matter surface, including the normal and
        tangential components, use a rule that keeps a separate value for each tissue at an
        interface node, such as tissue SPR or harmonic recovery. A single nodal value mixes the
        gray-matter and CSF fields at the gray-matter boundary.
  \item Compare fields from two codes in the same representation. The cuNIBS nodal SPR field
        differed from the SimNIBS element field by a median relative difference measure of
        $0.14$, against $1.4\times10^{-4}$ when both were left on elements
        \parencite{achanta2026cunibs}. The measure is the norm of the difference of two fields after
        each is scaled to unit norm \parencite{meijs1989eeg}.
\end{enumerate}

These recommendations agree with those of \textcite{vanhoornweder2023outcomes}
and \textcite{soldati2020errors}, who advised reporting a high percentile instead of
the maximum because the maximum is unstable in tetrahedral head models. The present results identify
the recovery rule as one cause of that instability, and show that it acts at the gray-matter
boundary, where the peak lies. Where two maxima differ by a few percent, a change of rule of the
same size moves the peak between them. Normal and tangential components are used in a substantial fraction
of surface-level outcome measures \parencite{vanhoornweder2023outcomes} and in studies that relate the
field to cortical geometry \parencite{bungert2017where, laakso2018where}, so the choice of rule also
reaches conclusions about which part of a gyrus is stimulated. By default, SimNIBS interpolates to
the middle gray-matter surface within each tissue, which corresponds to tissue SPR
(\cref{sec:methods:recovery}). Surface maps made with that default therefore used a per-tissue
rule, and maps made with \texttt{continuous=True} used one value per node. On that surface the normal
component depended little on the rule and the peak about half as much as in the volume
(\cref{sec:results:location}), so the choice matters most for quantities read at the gray-matter
boundary or from the volume mesh. A peak read from the
volume mesh is an element-field value.

\subsection{Relation to other work}
\label{sec:discussion:related}

\textcite{gomez2020accuracy} found that SPR reduced the error of first-order models over a
region. Our results agree, and explain why such a measure did not reveal the
interface: on the layered sphere, nodal SPR had a lower error over the shell than tissue SPR, while
at the manufactured interfaces it did not converge. A regional error combines the interior, where
SPR converges faster than the element field, with the interface, where a single nodal value cannot
converge, and the interior dominates. Gomez et al also observed no gain from SPR where a
compartment was one tetrahedron thick, which is the case where every node of the compartment lies
on an interface.

Harmonic recovery extends patch recovery \parencite{zienkiewicz1992spr1, zienkiewicz1992spr2,
zhang2005ppr} with a constraint from the governing equation. Other variants impose equilibrium,
boundary and compatibility conditions \parencite{rodenas2007sprc}, enforce equilibrium over each patch
\parencite{boroomand1997rep}, or use bases drawn from the solution space, as Trefftz methods do
\parencite{kita1995trefftz}. Here the constraint is Laplace's equation for the potential within one
tissue. The subdomain fit of \textcite{guo2018recoveryI} corresponds to the unconstrained
quadratic fit of \cref{app:ablation}; immersed finite element and Nitsche formulations change the discretization
instead \parencite{guo2017recoveryII, guo2018recoveryIII, li2003ifem}. Like the method of Guo and Yang,
harmonic recovery acts on the solved potential and leaves the discretization unchanged. It differs
in the constraint, which keeps cubic fits stable on half-ball patches. Boundary element methods
obtain the field on either side of an interface directly from the surface charge
\parencite{makarov2018bemfmm, makarov2020toolkit}, and adaptive refinement of the surface mesh
\parencite{wartman2024adaptive} has resolved the field across the thin meninges between the skull and
the cortex \parencite{weise2022meninges}. The problem studied here is specific to volume finite-element
models.

\subsection{Use in other pipelines}
\label{sec:discussion:portability}

Harmonic recovery needs a conforming tetrahedral mesh with a tissue label on each element,
isotropic conductivity within each tissue and coil sources outside the head, which standard TMS
finite-element pipelines provide, and it can be applied to any solved P1 potential. It added $4\%$
to the cost of a placement (\cref{sec:results:payoff}).

Transcranial electrical stimulation has no $\partial \bm{A}/\partial t$, so its potential is
harmonic within each isotropic tissue and the method should apply away from the electrodes, which
we did not test. Nodes on an electrode surface, where the boundary condition is imposed, would need
separate treatment.

\subsection{Limitations}
\label{sec:discussion:limitations}

\Cref{eq:harmonic} requires isotropic conductivity and no current source inside the tissue. With a
conductivity tensor, $\nabla \cdot (\sigma \nabla v)$ does not reduce to the Laplacian and the
harmonic basis no longer applies; tissue SPR keeps a value per tissue without that assumption and
is the alternative for anisotropic models.

The half-ball patch models a locally flat interface between two tissues. At the least coherent
interfaces, $14\%$ of the interface samples, the interface-condition residual of harmonic recovery
was higher than that of tissue SPR, and at nodes with three or more tissues, $1\%$ of nodes, the
two rules had nearly equal residuals (\cref{app:residual}). The fits on the two sides of an interface are
independent. A joint fit could enforce \cref{eq:jump} at the shared node, but it needs a reliable
interface normal, which is least reliable at these nodes.

The head models have no exact solution. The reference there is the rule with the lowest error on
the problems that have one, and the interface-condition residual is the only check made on the
heads themselves. All head-model results are at the default mesh density of CHARM. On the
manufactured problems, the interface error of tissue SPR fell at first order under refinement and
that of nodal SPR did not fall, so on finer meshes the difference between tissue SPR and harmonic
recovery should shrink and that of nodal SPR should remain.

All results are for first-order elements. A second-order field varies within each element and is
two-sided at an interface without recovery; whether its peak depends less on post-processing was
not tested.

\section{Conclusion}
\label{sec:conclusion}

The peak field, its location and surface maps reported from first-order TMS models depend on the
gradient-recovery rule. Across 400 subject-target pairs, the two SPR rules gave a peak field a
median of $1.8\%$ and $2.3\%$ below that of harmonic recovery, about half its $4.1\%$ coefficient
of variation under conductivity uncertainty, and moved the peak by a median of $0.5$ and
$1.4\,\mathrm{mm}$. Region-of-interest means and the center of gravity changed less than under
conductivity uncertainty. A rule that keeps one value per node cannot represent the jump in the normal field at a tissue interface.
Harmonic-constrained patch recovery fits the potential within each tissue, converges at the
interface where nodal SPR does not, and adds about $4\%$ to the cost of a placement. Studies should
report the recovery rule with peak-based measures and surface maps, and rely on the center of
gravity or a high percentile where the rule cannot be controlled.

\section*{Acknowledgements}

We acknowledge NSF Major Research Instrumentation Award \#2316003 for supporting access to GPU
infrastructure used to run the electric-field simulations and associated computational analyses
reported here. Computing resources were provided by the High Performance Research Computing (HPRC)
core facility at Virginia Commonwealth University (\url{https://hprc.vcu.edu}). We thank the Human Connectome Project for the structural data underlying the head models. The Young
Adult data were provided by the WU-Minn Consortium (Principal Investigators: David Van Essen and
Kamil Ugurbil; 1U54MH091657), funded by the 16 NIH Institutes and Centers that support the NIH
Blueprint for Neuroscience Research and by the McDonnell Center for Systems Neuroscience at
Washington University. We thank \textcite{berger2025dataset} for selecting the 100
subjects and distributing their scans.

\section*{Author contributions}

Sriman Achanta designed the study, developed the software, performed the analyses and validation,
prepared the figures, and wrote the manuscript. Sergey N Makaroff reviewed the manuscript. Ravi L
Hadimani reviewed the manuscript and provided funding.

\section*{Code availability}

cuNIBS is released under the GPL-3.0 license at \url{https://github.com/vcubiomag/cunibs} as a
Python package with CUDA kernels. Every reported value was measured with cuNIBS v0.7.0, and the
benchmark suite in the same release regenerates every figure and table from the released head
models, following the guidance of \textcite{pelot2025sharing}.

\section*{Data availability}

The 100 head models and the resolution ladder used here are openly available under CC BY 4.0
\parencite{achanta2026heads}, as HDF5 files that cuNIBS reads directly. They were built from the scans
distributed by \textcite{berger2025dataset} under CC BY 4.0, which come from the Human
Connectome Project Young Adult release \parencite{vanessen2013hcp}; per-subject identifiers are included.
The middle gray-matter surfaces of the head models are available from the corresponding author on
request.
Coil models are the published database of \textcite{drakaki2022coils}, and the
comparison code is SimNIBS 4.6 \parencite{saturnino2019simnibs}, used unmodified through a pinned
environment included with the benchmark suite.

\section*{Ethics}

This work is a computational analysis of existing, de-identified structural MRI from the Human
Connectome Project, used under its data use terms. The original acquisitions were approved by the
institutional review boards responsible for that study, with informed consent from all participants.

\section*{Conflicts of interest}
R.L.H. has two granted patents on transcranial magnetic stimulation coils (US10792508B2 and US11547867B2), one granted patent on an anatomically accurate brain phantom for neuromodulation (US11373552B2), two pending patent applications on TMS coils (US20220241605A1 and US20170120065A1), and two submitted patent applications, one on a TMS stimulator (63/334,767) and one on an animal anatomically accurate brain phantom for neuromodulation (63/217,972). R.L.H. is also a stakeholder in RAM Phantoms LLC, a Virginia Commonwealth University spin-off company. The remaining authors declare no competing interests.

\clearpage

\printbibliography

\clearpage
\appendix
\counterwithin{table}{section}
\counterwithin{figure}{section}
\renewcommand{\thetable}{\thesection\arabic{table}}
\renewcommand{\thefigure}{\thesection\arabic{figure}}
\section{Convergence at interfaces with known solutions}
\label{app:convergence}

The planar problem is a cube of side $100\,\mathrm{mm}$ split at its mid-plane, and the spherical
problem a shell between radii of 30 and $70\,\mathrm{mm}$ split at $50\,\mathrm{mm}$. One side has
the conductivity of gray matter and the other that of CSF, a ratio of $6.0$. The exact potential is
harmonic on each side and satisfies the interface conditions: a cosine along the interface with an
exponential profile across it in the cube, and a solid harmonic of degree 4 in the shell. It is
imposed on the outer boundary, whose nodes are excluded from the errors, and there is no coil field.
The mesh spacing ranged from $10$ to $1.8\,\mathrm{mm}$ in the cube and from $10$ to
$0.63\,\mathrm{mm}$ across the shell. \Cref{tab:convergence} lists the observed orders.

\begin{table}[H]
  \centering
  \caption{Observed convergence orders at planar and spherical conductivity interfaces. The
  perturbation of interior nodes is a fraction of the local spacing. Orders are fitted over six
  planar and five spherical meshes; the last column fits the three finest spherical meshes at the
  interface. Parentheses give the standard error of the slope in the last digit. The element field
  has no nodal value and so no interface order. Bold marks the highest interface order in each
  column.}
  \vspace{10pt}
  \label{tab:convergence}
  \small
  \begin{tabular}{llrrrrr}
    \toprule
    & & \multicolumn{2}{c}{planar, perturbation} & \multicolumn{3}{c}{spherical, perturbation} \\
    \cmidrule(lr){3-4}\cmidrule(lr){5-7}
    Rule & & $0$ & $0.25$ & $0$ & $0.25$ & finest three \\
    \midrule
    Element field & interior & 0.99 & $0.98(1)$ & 1.01 & $1.01(0)$ & -- \\
    \midrule
    Nodal SPR      & interior  & 2.00    & $1.01(1)$  & 1.76 & $1.66(8)$  & --        \\
                   & interface & $-0.01$ & $-0.01(0)$ & 0.17 & $0.18(7)$  & $0.03(1)$ \\
    \addlinespace
    Tissue SPR     & interior  & 2.00 & $1.01(1)$ & 1.76 & $1.66(8)$  & --        \\
                   & interface & 0.97 & $0.97(1)$ & 1.15 & $1.15(1)$  & $1.12(2)$ \\
    \addlinespace
    Harmonic recovery & interior  & 2.12 & $1.10(2)$ & 2.02 & $1.99(8)$  & -- \\
                      & interface & $\mathbf{2.37}$ & $\mathbf{1.06(3)}$ & $\mathbf{1.94}$
                                  & $\mathbf{1.90(11)}$ & $\mathbf{1.93(17)}$ \\
    \bottomrule
  \end{tabular}
\end{table}

The planar interface order of harmonic recovery on the unperturbed meshes is two. The fitted value of
$2.37$ includes coarse meshes that are not yet asymptotic, and the three finest meshes alone gave
$2.13(3)$. On the planar meshes, perturbing the nodes lowered the second-order rates of the recovery
rules to about first order. The spherical meshes were less affected because their perturbation is a fraction of the radial spacing, their smallest edge.

The layered sphere was solved on four meshes. On the finest, with $2.23$M tetrahedra, the error over
the inner shell was $9.4\times10^{-4}$ for harmonic recovery, $1.9\times10^{-3}$ for nodal SPR,
$9.3\times10^{-3}$ for tissue SPR and $1.3\times10^{-2}$ for the element field.
\Cref{sec:discussion:related} explains why nodal SPR had a lower error than tissue SPR over the
shell.

\section{Interface-condition residual}
\label{app:residual}

On the manufactured problems, the residual of \cref{eq:jumpres} was $2.4$ to $9.4$ times the true
interface error. For the exact field it vanished at the planar interface. At the spherical interface
the flat faces of the mesh leave a residual even for the exact field. At a mesh spacing of
$1.25\,\mathrm{mm}$, comparable to a head model, this floor was $0.15$ of the residual of harmonic
recovery. \Cref{tab:jump} gives the residuals in the head models and \cref{tab:coherence} groups them
by local interface geometry.

\begin{table}[H]
  \centering
  \caption{Interface-condition residuals (\cref{eq:jumpres}) over 400 subject-target pairs. Values
  are medians of per-placement medians; intervals are $95\%$ bootstrap intervals over subjects.
  The element field is evaluated on faces rather than nodes.}
  \vspace{10pt}
  \label{tab:jump}
  \begin{tabular}{lrrr}
    \toprule
    Rule & Normal current & Interval & Tangential field \\
    \midrule
    Element field      & 0.090 & $[0.089, 0.091]$ & 0.003 \\
    Nodal SPR          & 0.112 & $[0.109, 0.115]$ & 0 \\
    Tissue SPR         & 0.079 & $[0.078, 0.080]$ & 0.026 \\
    Harmonic recovery  & \textbf{0.071} & $[0.070, 0.072]$ & 0.028 \\
    \bottomrule
  \end{tabular}
\end{table}

The advantage of harmonic recovery over tissue SPR varied little between placements: the ratio of
their normal-current residuals had an interquartile range of $1.09$ to $1.13$. The element field had
the smallest tangential residual because two tetrahedra sharing a face have nearly equal tangential
fields.

\begin{table}[H]
  \centering
  \caption{Median normal-current residual by local interface geometry over 400 subject-target
  pairs, grouped by the coherence deficit of the incident faces (\cref{sec:methods:residual}) and
  by the number of tissues at the node.}
  \vspace{10pt}
  \label{tab:coherence}
  \begin{tabular}{lrr}
    \toprule
    Interface samples & Harmonic recovery & Tissue SPR \\
    \midrule
    Coherence deficit $\le 10^{-3}$          & \textbf{0.058} & 0.082 \\
    Coherence deficit $10^{-3}$ to $10^{-2}$ & \textbf{0.063} & 0.083 \\
    Coherence deficit $10^{-2}$ to $10^{-1}$ & 0.083 & 0.084 \\
    Coherence deficit $> 10^{-1}$            & 0.081 & \textbf{0.069} \\
    \addlinespace
    Two tissues                       & \textbf{0.069} & 0.077 \\
    Three or more tissues             & 0.161 & 0.164 \\
    \bottomrule
  \end{tabular}
\end{table}

Nodes with three or more tissues were a median $1.0\%$ of the nodes of a head model and carried
$4.7\%$ of the interface samples.

\section{Contribution of recovery target, degree and constraint}
\label{app:ablation}

Harmonic recovery differs from tissue SPR in three respects: it fits the potential rather than the
field, it uses cubic polynomials, and it restricts them to a harmonic basis. To separate them, we
refitted the same potentials over the same patches of the manufactured problems with full and
harmonic bases at quadratic and cubic degree (\cref{tab:ablation}). A quadratic potential has a
linear gradient, the degree that tissue SPR fits to the field, so the step from tissue SPR to the
unconstrained quadratic isolates the change of target. That quadratic is the per-tissue form of
polynomial preserving recovery (PPR) \parencite{zhang2005ppr} and corresponds to the subdomain fit
of \textcite{guo2018recoveryI}.

\begin{table}[H]
  \centering
  \caption{Recovery ablation at the manufactured interfaces, with interior nodes perturbed by a
  quarter of the local spacing. \emph{Order} is the interface convergence order (over the three
  finest meshes at the spherical interface), \emph{error} the relative error at the finest mesh and
  \emph{fell back} the fraction of interface slots that used a lower basis.}
  \vspace{10pt}
  \label{tab:ablation}
  \small
  \setlength{\tabcolsep}{4pt}
  \begin{tabular}{llrrrrrr}
    \toprule
    & & \multicolumn{3}{c}{planar interface} & \multicolumn{3}{c}{spherical interface} \\
    \cmidrule(lr){3-5}\cmidrule(lr){6-8}
    Method & Fit, basis & Order & Error & Fell back & Order & Error & Fell back \\
    \midrule
    Tissue SPR          & field, 4 linear            & 0.97 & $1.62\times10^{-2}$ & -- & 1.12 & $2.44\times10^{-2}$ & -- \\
    Per-tissue PPR      & potential, 10 quadratics    & 1.64 & $1.82\times10^{-3}$ & 0.000 & 1.66 & $1.43\times10^{-2}$ & 0.000 \\
    Harmonic quadratic  & potential, 9 harmonic       & 1.71 & $1.30\times10^{-3}$ & 0.000 & 1.82 & $1.02\times10^{-2}$ & 0.000 \\
    Full cubic          & potential, 20 cubics        & 1.04 & $3.53\times10^{-3}$ & 0.049 & 1.50 & $1.19\times10^{-2}$ & 0.796 \\
    Harmonic recovery   & potential, 16 harmonic      & 1.06 & $8.57\times10^{-4}$ & 0.000 & 1.93 & $2.80\times10^{-3}$ & 0.000 \\
    \bottomrule
  \end{tabular}
\end{table}

Most unconstrained cubic fits at the spherical interface exceeded the amplification bound and fell
back to full quadratics, so the full-cubic row is mostly quadratic. The factors given in
\cref{sec:results:verification} therefore follow the path through the harmonic quadratic, where every
fit kept its intended degree. At the spherical interface slots where the unconstrained cubic was
accepted, the constraint halved the error ($3.3\times10^{-3}$ against $6.4\times10^{-3}$).

The bound of 50 did not limit harmonic recovery. Its cubic fits at the two interfaces had
amplification bounds of at most $15.4$, and the unconstrained cubic fits of at least $23.2$. In the
head models, harmonic recovery fell back to the linear basis or to no fit at $0.016\%$ of the slots.
In the interior the constraint did not reduce accuracy: the cubic order was $1.99(8)$ with it and
$1.83(7)$ without it on the spherical meshes, and $1.10(2)$ and $1.01(1)$ on the planar ones.

\section{Reported quantities and dependence on the coil}
\label{app:payoff}

\Cref{tab:payoff} lists the median change in each reported quantity relative to harmonic recovery,
beside its variation over the conductivity prior.

\begin{table}[H]
  \centering
  \caption{Median change in reported quantities relative to harmonic recovery over 400
  subject-target pairs. Percentages are signed; displacements are in mm. The last column is the
  median coefficient of variation over the conductivity prior, and for the center of gravity its
  root-mean-square displacement over the draws.}
  \vspace{10pt}
  \label{tab:payoff}
  \begin{tabular}{lrrrr}
    \toprule
    Quantity & Element field & Nodal SPR & Tissue SPR & Conductivity \\
    \midrule
    Peak field (\%) & $+11.13$ & $-2.31$ & $-1.84$ & $4.1$ \\
    $99.9$th percentile (\%) & $+1.65$ & $-0.76$ & $-0.53$ & $2.5$ \\
    ROI mean (\%) & $+0.96$ & $+0.14$ & $+0.24$ & $4.9$ \\
    Focality (\%) & $-0.84$ & $+3.55$ & $+1.96$ & $7.7$ \\
    \addlinespace
    Peak location (mm) & $5.22$ & $1.41$ & $0.51$ & -- \\
    Center of gravity (mm) & $0.18$ & $0.49$ & $0.13$ & $0.60$ \\
    \bottomrule
  \end{tabular}
\end{table}

The $95\%$ intervals of the median peak displacement from harmonic recovery were
$[3.85, 6.58]\,\mathrm{mm}$ for the element field, $[1.17, 1.67]\,\mathrm{mm}$ for nodal SPR and
$[0.46, 0.61]\,\mathrm{mm}$ for tissue SPR.

Over the 25 database coils, the medians over coils of the tissue SPR, nodal SPR and element-field
displacements were $0.51$, $1.55$ and $7.38\,\mathrm{mm}$, close to those of the C-B70 for the two
SPR rules. The element-field displacement was largest for the circular MagVenture C-100, MC-125 and
MMC-140-II coils, at $19.6$ to $21.6\,\mathrm{mm}$. It was not correlated with the coil footprint,
which spans $65$ to $222\,\mathrm{mm}$ (Spearman $-0.01$).

\end{document}